\documentclass[11pt,a4paper]{amsart}
\usepackage[utf8]{inputenc}
\usepackage[a4paper,margin=2.5cm]{geometry}
\usepackage{amsmath,amssymb,amsthm,mathtools,abraces}
\usepackage[hypertexnames=false,hyperfootnotes=false,colorlinks=true,linkcolor=blue,%
citecolor=purple,filecolor=magenta,urlcolor=cyan]{hyperref}

\usepackage{amssymb}
\usepackage{amsmath, mathrsfs}
\allowdisplaybreaks[1]
\usepackage{graphicx,color}
\usepackage{wrapfig,framed}

\usepackage{extpfeil}

\usepackage{color}

\usepackage{mathtools}

\usepackage{mathdots}

\usepackage{lscape}

\usepackage{makecell}

\usepackage{tikz}
\usetikzlibrary{arrows.meta}
\usetikzlibrary{decorations.markings}

\usepackage{caption}

\usepackage[normalem]{ulem}

\newlength{\markwidth}
\theoremstyle{plain}
\newtheorem{theorem}{Theorem}
\newtheorem{prop}{Proposition}
\newtheorem{lemma}{Lemma}
\newtheorem{cor}{Corollary}
\newtheorem{cnj}{Conjecture}
\newtheorem*{theorem'}{Theorem\ 1'}
\theoremstyle{definition}
\newtheorem{defi}{Definition}
\newtheorem*{remark}{Remark}

\newcommand{\beq}{\begin{equation}}
\newcommand{\eeq}{\end{equation}}
\newcommand{\nn}{\nonumber}

\newcommand{\QQ}{{\mathbb Q}}
\newcommand{\RR}{{\mathbb R}}
\newcommand{\CC}{{\mathbb C}}
\newcommand{\ZZ}{{\mathbb Z}}

\newcommand{\tr}{{\rm tr}}
\newcommand{\bt}{{\bf t}}
\newcommand{\bS}{{\bf S}}
\newcommand{\bT}{{\bf T}}
\newcommand{\e}{\epsilon}
\newcommand{\p}{\partial}

\newcommand{\ad}{{\rm ad}}
\newcommand{\Ker}{{\rm Ker}}
\newcommand{\blueag}{{\rm diag}}
\newcommand{\TT}{{\mathcal{T}}}
\newcommand{\Tr}{{\rm Tr}}

\numberwithin{equation}{section}

\title{Kontsevich-type Matrix models for Gromov--Witten invariants of $\mathbb{P}^1$-orbifolds}

\author[Alexander Alexandrov]{Alexander Alexandrov}
\address{A.~A.: Center for Geometry and Physics, Institute for Basic Science (IBS), Pohang 37673, Korea}
\email{alex@ibs.re.kr}

\author[Zhengfei Huang]{Zhengfei Huang}
\address{Z.~H.: School of Mathematical Sciences, University of Science and Technology of China, 230026 Hefei, P.R. China}
\email{huangzf063@mail.ustc.edu.cn}

\author[Di Yang]{Di Yang}
\address{D.~Y.: School of Mathematical Sciences, University of Science and Technology of China, 230026 Hefei, P.R. China}
\email{diyang@ustc.edu.cn}


\begin{document}

\begin{abstract} 
Based on the matrix-resolvent method for the bigraded Toda hierarchy and KP integrability, we construct Kontsevich-type matrix models for Gromov--Witten invariants of certain $\mathbb{P}^1$-orbifolds. 
\end{abstract}

\maketitle
\tableofcontents
\setcounter{tocdepth}{1}

\section{Introduction}

Since the breakthrough work of Kontsevich~\cite{Kont92}, the construction of matrix models for invariants associated with moduli spaces of Riemann surfaces -- interpreted physically in terms of topological gravity and topological string theory -- has attracted significant attention from both physicists and mathematicians. Matrix models provide a powerful framework for establishing connections between seemingly different problems and, in particular, for making explicit the linear equations encoded by Virasoro constraints and their generalizations.

Despite this interest, progress, although substantial, has remained somewhat limited. In particular, most known examples admitting a simple matrix model description correspond to relatively simple target geometries. Typically, the target space is either a point or a Riemann sphere, possibly equipped with additional structure.

This restriction is closely related to the integrable properties of the corresponding generating functions: in such cases, their certain specifications are known to be governed by the KP and Toda integrable hierarchies. Indeed, the most extensively studied families of matrix models are deeply intertwined with the determinantal structures inherent in the KP and Toda hierarchies, which arise naturally from the free-fermionic formulation underlying them.

For instance, the Kontsevich--Witten tau-function belongs to a family describing the $r$-spin intersection numbers of the Witten class, and Kontsevich-type matrix models exist for both positive and negative values of $r$~\cite{AvM92,IZ92,KMMMZ92,KMMM93,MMS96,AD25,ABDKS25,CGG25}. The corresponding generating functions can be naturally viewed as reductions of the KP integrable hierarchy.

Several matrix models have been proposed to describe Gromov--Witten invariants associated with 
$\mathbb{P}^1$~\cite{ADKMV06,Ale21,BR21,N22,EY94,EHY95}. In this setting, the Toda hierarchy and its reductions play a central role. The main goal of this paper is to investigate a large family of models also related to $\mathbb{P}^1$, namely those describing Gromov--Witten invariants of $\mathbb{P}^1$-orbifolds.  

An efficient method to compute the logarithmic derivatives of tau-functions for integrable systems, called the matrix-resolvent (MR) method, was introduced in~\cite{BDY16,BDY21,DY17} (cf.~\cite{Zhou25}). 
It can be applied to many integrable hierarchies, including the Ablowitz--Ladik hierarchy, the $n$-wave hierarchy, and the bigraded Toda hierarchy of $(m_1,1)$-type~\cite{CY22,Dub20,DVY22, DY20, FYZ23,DYZ21,Y20}.

If the resolvent from MR description has rank one, the MR description can be substituted by an equivalent description in terms of a scalar kernel. 
In particular, for the KdV hierarchy, and, more generally, for the KP hierarchy, the solution can be completely described by the Baker--Akhiezer kernel~\cite{GO89}, which is simply a two-point fermionic correlation function. Fermionic description is free, therefore all correlation functions can be described by Wick theorem as polynomial combinations of this kernel. For the connected ones an expression is particularly elegant~\cite{Zhou15}.
As the one-dimensional Toda lattice hierarchy (sometimes referred to as the Toda chain) can be embedded into the KP hierarchy with discrete variable considered as a parameter, the Baker--Akhiezer kernel description naturally extends to 
the Toda hierarchy, see~\cite{Y20, YZ25} for the explicit algorithm of the kernel construction in terms of the wave functions. One of the goals of this paper is to extend this description to the case of the bigraded Toda hierarchy. Here, again, we reduce the bigraded Toda hierarchy to the KP hierarchy, that always can be described by a kernel.
Eventually, this description leads to the explicit description of the KP tau-functions for the specific family of the bigraded Toda tau-functions, namely those describing Gromov--Witten invariants of $\mathbb{P}^1$-orbifolds, by the Kontsevich-type matrix models.

Let $\mathbb{P}^1_{m_1,m_2}$ be the orbifold complex projective line obtained from $\mathbb{P}^1$ by adding
$\mathbb{Z}_{m_1}$ and $\mathbb{Z}_{m_2}$ orbifold points. 
Recall that the orbifold cohomology of $\mathbb{P}^1_{m_1,m_2}$ is given by
\beq
H_{\rm orb}(\mathbb{P}^1_{m_1,m_2})=H(I\mathbb{P}^1_{m_1,m_2})=H^0(\mathbb{P}^1_{m_1,m_2})\oplus H^2(\mathbb{P}^1_{m_1,m_2})\oplus\bigoplus_{i=1}^2\bigoplus_{j=1}^{m_i-1}H^0(B\mu_{m_i}(j)),
 \eeq 
where $I\mathbb{P}^1_{m_1,m_2}$ is the inertia orbifold of $\mathbb{P}^1_{m_1,m_2}$ and 
 $B\mu_{m_i}(j)\cong B\mu_{m_i}$ is the classifying stack of the group of $m_i$th roots of unity. 
The orbifold cohomology $H_{\rm orb}(\mathbb{P}^1_{m_1,m_2})$ carries a non-degenerate orbifold Poincar\'e pairing 
$\langle\,,\rangle^{\mathbb{P}^1_{m_1,m_2}}$. 
Fix a basis $(\phi_{a})_{a=0,\dots,\ell-1}$ of $H_{\rm orb}(\mathbb{P}^1_{m_1,m_2})$, homogeneous with respect to the orbifold degree, 
as follows: $\phi_0=1\in H^0(\mathbb{P}^1_{m_1,m_2})$, $\phi_{m_1}={\rm [pt]} \in H^2(\mathbb{P}^1_{m_1,m_2})$, 
$\phi_a=1 \in H^0(B\mu_{m_1}(a))$ for $a=1,\dots,m_1-1$, and 
$\phi_a=1 \in H^0(B\mu_{m_2}(\ell-a))$ for $a=m_1+1,\dots,\ell-1$. 
Here and below
\beq
 \ell:=m_1+m_2.
 \eeq 
The products between elements in this basis under the orbifold Poincar\'e pairing $\langle\,,\rangle^{\mathbb{P}^1_{m_1,m_2}}$ are given by 
\begin{align}
\langle\phi_0,\phi_{m_1}\rangle^{\mathbb{P}^1_{m_1,m_2}}&=\langle\phi_{m_1}, \phi_0\rangle^{\mathbb{P}^1_{m_1,m_2}}=1,\\ 
\quad \langle\phi_a,\phi_{m_1-a}\rangle^{\mathbb{P}^1_{m_1,m_2}}&=\frac1{m_1} \;\;(a=1,\dots,m_1-1),\\ 
\langle\phi_a,\phi_{\ell+m_1-a}\rangle^{\mathbb{P}^1_{m_1,m_2}}&=\frac1{m_2}\;\;(a=m_1+1,\dots,\ell-1),
\end{align}
and vanish otherwise.
For more details about the orbifold cohomology of $\mathbb{P}^1_{m_1,m_2}$ see~\cite{AGV02,AGV08,CR02,CR04,MT08}.
Let $\mathcal{L}_i$ be the $i$th tautological line bundle on $\overline{\mathcal{M}}_{g,n}(\mathbb{P}^1_{m_1,m_2},d)$, and 
 $\psi_i \coloneqq c_1(\mathcal{L}_i),$ $i=1,\dots,n$. 
Denote by ${\rm ev}_i :   \overline{\mathcal{M}}_{g,n}(\mathbb{P}^1_{m_1,m_2},d)\rightarrow I\mathbb{P}^1_{m_1,m_2}$ the $i$th evaluation map.
The genus $g$ and degree $d$ Gromov--Witten invariants 
of $\mathbb{P}^1_{m_1,m_2}$ are integrals of the form
\beq\label{corr-gd}
\int_{\left[\overline{\mathcal{M}}_{g,n}(\mathbb{P}^1_{m_1,m_2}, \,d)\right]^{\rm virt}} 
{\rm ev}_1^*(\phi_{a_1})  \cdots  {\rm ev}_n^*(\phi_{a_n}) \, \psi_1^{i_1} \cdots \psi_n^{i_n} \; \eqqcolon \;  
\langle \tau_{i_1}(\phi_{a_1}) \cdots \tau_{i_n}(\phi_{a_n})  \rangle_{g,d}  \,.
\eeq
Here
$a_1,\dots,a_n\in\{0,\dots,\ell-1\},\, i_1,\dots,i_n\geq 0$, and $\left[\, \overline{\mathcal{M}}_{g,n}(\mathbb{P}^1_{m_1,m_2},d)\right]^{\rm virt}$ denotes the 
virtual fundamental class.
When $m_1=m_2=1$, above are the Gromov--Witten (GW) invariants of $\mathbb{P}^1$.
Consider the following generating series of the GW invariants of $\mathbb{P}^1_{m_1,m_2}$:
\beq\label{defi-F}
\mathcal{F}_{m_1,m_2} \coloneqq
\sum_{n\ge0}\frac1{n!}
\sum_{\substack{0\le a_1,\dots,a_n\le \ell-1\\i_1,\dots,i_n\ge0}}
t^{a_1}_{i_1}\dots t^{a_n}_{i_n}
\sum_{g\ge0}\sum_{d\ge0}
\e^{2g-2}
\langle\tau_{i_1}(\phi_{a_1})\dots\tau_{i_n}(\phi_{a_n})\rangle_{g,d},
\eeq 
so that $\epsilon^2 \mathcal{F}_{m_1,m_2}$ is a series of $t^a_i, a=0,\dots,\ell-1, i\ge0$ and $\e$.
This generating series is called the free energy, and its exponential 
\beq
Z_{m_1,m_2}\coloneqq e^{\mathcal{F}_{m_1,m_2}}
\eeq
is called the partition function of GW invariants of $\mathbb{P}^1_{m_1,m_2}$.

Let
\beq\label{qa}
q_a\coloneqq\left\{\begin{array}{ll}\frac a{m_1},\quad \quad&a=1,\dots,m_1,\\
\frac{\ell-a}{m_2},&a=m_1+1,\dots,\ell-1.\end{array}\right.
\eeq
For $a_1,\dots,a_k=1,\dots,\ell-1$, define the {\it $k$-point functions of GW invariants of $\mathbb{P}^1_{m_1,m_2}$} by
\beq
F_{a_1,\dots,a_k}(\lambda_1,\dots,\lambda_k;Q;\e):=
\sum_{i_1,\dots,i_k}\prod_{j=1}^k
\frac{Q^{(1-q_{a_j})\rho}\e^{q_{a_j}}q_{a_j,i_j}}{\lambda_j^{i_j+q_{a_j}+1}}
\sum_{g,d\ge0}\e^{2g-2}Q^d
\langle\tau_{i_1}(\phi_{a_1})\dots\tau_{i_k}(\phi_{a_k})\rangle_{g,d},
\eeq
where  $\rho:=\frac{m_1m_2}{m_1+m_2}$,
\beq\label{qai}
q_{a,i}:=(q_a)_{i+1}(m_1\delta_{a<m_1}+\delta_{a,m_1}+m_2\delta_{a>m_1}),
\eeq
and $(z)_a:= z(z+1)\dots (z+a-1)$ is the Pochhammer symbol.

Recall that the {\it topological difference equation of $(m_1,m_2)$-type} is defined~\cite{HY25} (cf.~\cite{DYZ20}) by
\beq\label{TDE}
M(z-1,s)W(z,s)=W(z,s)M(z,s),
\eeq
where
\beq
W(z,s):=\left(z-\frac12\right)e_{1,m_1}-se_{1,\ell}+s\sum_{i=2}^\ell e_{i,i-1},
\eeq
 for an $\ell\times\ell$ matrix-valued function $M(z,s)$.
 It was proved in~{\cite[Theorem~1]{HY25}} that
there exist unique formal solutions $M_a(z,s)$ in $z^{1-q_a}{\rm Mat}\left(\ell \times \ell,\CC(s)((z^{-1}))\right)$, $a= 1,\dots,\ell- 1$, to the topological difference equation of $(m_1,m_2)$-type~\eqref{TDE} such that
\beq
M_a(z,s)=z^{1-q_a}(K_a^{\mathbb{P}^1_{m_1,m_2}}+O(z^{-1})),
\eeq
where
$$ 
K_a^{\mathbb{P}^1_{m_1,m_2}}=
\left\{\begin{array}{ll}
\sum_{j=1}^{a} e_{j,m_1-a+j}, &a=1,\dots,m_1, \\
-\sum_{j=1}^{\ell-a} e_{a+j,m_1+j},&a=m_1+1,\dots,\ell-1.
\end{array}\right.   
$$
The following MR statement was proved for the case when $m_1=m_2=1$ in~\cite{DYZ20,Mar18}. 
In~\cite{HY25} it was stated as a conjecture and was proved for the case when one of $m_1, m_2$ is~$1$. Below in Section~\ref{section:proof} 
we prove it in full generality.
\begin{theorem}\label{conj}
For $k\ge2$ and $a_1,\dots,a_k=1,\dots,\ell-1$,
$k$-point functions of GW invariants of $\mathbb{P}^1_{m_1,m_2}$
have the following expressions:
\begin{align}
&F_{a_1,\dots,a_k}(\lambda_1,\dots,\lambda_k;Q;\epsilon)
=-\sum_{\sigma\in S_k/C_k}
\frac{\Tr \, M_{a_{\sigma(1)}} \left(\frac{\lambda_{\sigma(1)}}{\e},\frac { Q^\rho}\e\right)\cdots 
M_{a_{\sigma(k)}}\left(\frac{\lambda_{\sigma(k)}}{\e},\frac{ Q^\rho}\e\right)}{\prod_{i=1}^k (\lambda_{\sigma(i)}-\lambda_{\sigma(i+1)})}
\\
&-\delta_{k,2}
\frac{\delta_{a_1+a_2, m_1}
(a_1\lambda_1+a_2\lambda_2)+\delta_{a_1,m_1} \delta_{a_2,m_1}m_1\lambda_1\lambda_2 \e
+\delta_{a_1+a_2, m_1+\ell}((\ell-a_1)\lambda_1+(\ell-a_2)\lambda_2)}
{ \lambda_1^{q_{a_1}}\lambda_2^{q_{a_2}} (\lambda_1-\lambda_2)^2 \e }.\nn
\end{align}
Here and below, it is understood that $\sigma(k+1)=\sigma(1)$ for $\sigma\in S_k$.
\end{theorem}

The first attempts to construct a matrix model description of the GW invariants of $\mathbb{P}^1$ go back to \cite{EY94,EHY95}. Another matrix model description for the stationary sector was conjectured in \cite{ADKMV06}. The first author of the present paper~\cite{Ale21} and, independently for the special case of $x=0$ Bertola--Ruzza~\cite{BR21}, derived the Kontsevich-type matrix model of the GW invariants of $\mathbb{P}^1$, essentially proving the conjecture of \cite{ADKMV06}.
Namely, in the Miwa parametrization with an external matrix $\Lambda=\blueag(\lambda_1,\dots,\lambda_N)$,
\begin{align}\label{OrigMM}
&Z_{1,1}\big|_{t^0_i=\delta_{i,0}x, \, t^1_i=i!\e \Tr\Lambda^{-i-1}, \, i\ge0}
=\frac{e^{\frac1\e\Tr((x-\Lambda)\log\Lambda+\Lambda)}}{\e^{\frac{N^2}{2}}}
\int_{\mathcal{H}_N}
e^{\frac1\e\Tr\left(Y\Lambda-e^Y+e^{-Y}+\left(\frac{N\e}2-x\right)Y\right)}
[d\mu(Y)].
\end{align}
Here the measure $[d\mu(Y)]$ is a non-canonical measure on the space of Hermitian matrices $Y$, namely, for a diagonalization $Y=U\widetilde YU^{\dagger}$ with $\widetilde Y=\blueag(y_1,\dots,y_N)$ being real diagonal and $U\in U(N)$ unitary, one defines
\beq
[d\mu(Y)]\coloneqq \frac1{(2\pi)^{\frac N2}\prod_{i=1}^N i!}\Delta(y)\Delta(e^y)[dU]\prod_{i=1}^N e^{-\frac{N-1}{2}y_i}dy_i,
\eeq
with 
\beq
\Delta(y)\coloneqq \prod_{1\le i<j\le N}(y_j-y_i)
\eeq 
being the Vandermonde determinant,
and $[dU]$ being the Haar measure on $U(N)$ normalized by $\int_{U(N)}[dU]=1$.

The Kontsevich-type matrix model for the stationary sector of GW invariants of $\mathbb{P}^1_{m_1,1}$ in the Miwa parametrization was also derived in \cite{Ale21}:
\begin{align}
&Z_{m_1,1}|_{t^{0}_{i}=\delta_{i,0}x, \,t^{a}_{i}=\delta_{a,m_1} i!\e \Tr\Lambda^{-i-1}, \, a=1,\dots,m_1, \, i\ge0}
\label{MI2}\\
&=\frac{e^{\frac1\e\Tr((x-\Lambda)\log\Lambda+\Lambda)}}{\e^{\frac{N^2}{2}}}
\int_{\mathcal{H}_N}
e^{\frac1\e\Tr\left(Y\Lambda-e^Y+\frac{e^{-m_1Y}}{m_1}+\left(\frac{N\e}2-x\right)Y\right)}
[d\mu(Y)].\nn
\end{align}
It reduces to \eqref{OrigMM} for $m_1=1$.

In this paper, we derive the Kontsevich-type matrix models of GW invariants of $\mathbb{P}^1_{m_1,m_2}$ that naturally generalizes \eqref{MI2} for arbitrary $m_1,m_2 \geq 1$. Let us consider two linear transformations of variables: 
\beq\label{chI}
t^{a}_{i,\mathrm{I}}\coloneqq \left\{\begin{array}{ll}\delta_{i,0}x,\quad \quad&a=0,\\
(m_1\delta_{a<m_1}+\delta_{a,m_1})\left(\frac a{m_1}\right)_{i+1}\e \,  T_{im_1+a}, &a=1,\dots,\ell-1,\end{array}\right.
\eeq
and
\beq\label{chII}
t^{a}_{i,\mathrm{II}}\coloneqq \left\{\begin{array}{ll}\delta_{i,0}x,\quad \quad&a=0,\\
(m_2\delta_{a>m_1}+\delta_{a,m_1})\left(\frac {\ell-a}{m_2}\right)_{i+1}\e \, T_{im_2+\ell-a}, &a=1,\dots,\ell-1,\end{array}\right.
\eeq
and denote  ${\bt_P}=\{t^{a}_{i,P}| {i\ge0},\, a=0,\dots,\ell-1\}$ for $P=\mathrm{I},\mathrm{II}$.
Let us also introduce a semi-classical prefactor:
\beq
{\mathcal C}_{m}\coloneqq m^{\frac N2}\frac{\Delta(\lambda^{m})}{\Delta(\lambda)}
\frac{e^{\frac1\e\Tr\left((x-\Lambda^{m}+\frac{m-1}{2}\e)\log\Lambda+\frac{\Lambda^{m}}{m}\right)}}{\e^{\frac{N^2}{2}}}.
\eeq

Then the main result of this paper is the following Kontsevich-type matrix models for the GW invariants of $\mathbb{P}^1_{m_1,m_2}$.
\begin{theorem}\label{MatInt}
We have
\begin{align}
Z_{m_1,m_2}({ \bt}_{\mathrm{I}})\big|_{T_i=\frac{1}{i}\Tr\Lambda^{-i}, i\ge1}
={\mathcal C}_{m_1}
\int_{\mathcal{H}_N}
e^{\frac1\e\Tr\left(Y\Lambda^{m_1}-\frac{1}{m_1}e^{m_1Y}+\frac{1}{m_2}e^{-m_2Y}+\left(\frac{N\e}2-x\right)Y\right)}
[d\mu(Y)],\label{matint1}
\end{align}
and $Z_{m_1,m_2}({ \bt}_{\rm II})$ is given by the same expression with permuted $m_1$ and $m_2$,
\begin{align}
Z_{m_1,m_2}({ \bt}_{\rm II})\big|_{T_i=\frac{1}{i}\Tr\Lambda^{-i}, i\ge1}
={\mathcal C}_{m_2}
\int_{\mathcal{H}_N}
e^{\frac1\e\Tr\left(Y\Lambda^{m_2}-\frac{1}{m_2}e^{m_2Y}+\frac{1}{m_1}e^{-m_1Y}+\left(\frac{N\e}2-x\right)Y\right)}
[d\mu(Y)].\label{matint2}
\end{align}
\end{theorem}
For the case $m_2=1$, equation~\eqref{matint2} reduces to~\eqref{MI2} and further reduces to~\eqref{OrigMM} for $m_1=1$.

Our construction is based on the MR method. 
Namely, we extend the MR method to the bigraded Toda hierarchy of general type 
and prove the conjecture of \cite{HY25} for $\mathbb{P}^1_{m_1,m_2}$. 
We also prove that two linear combinations of the matrix resolvents are of rank~$1$ and hence by Zhou's 
Theorem~\cite{Zhou15} (cf.~\cite{ABDKS25,YZ25} or see \eqref{KP-require}--\eqref{B-def} below) a tau-function of the bigraded Toda hierarchy
can always be reduced to the KP hierarchy in two different ways by a linear change of variables. For the GW invariants of $\mathbb{P}^1_{m_1,m_2}$ these KP tau-functions are the left-hand sides of~\eqref{matint1} and~\eqref{matint2}.

The rest of the paper is organized as follows. 
In Section~\ref{section:MR}, we generalize the MR method to the bigraded Toda hierarchy of general type.
In Section~\ref{section:BTH-KP}, we investigate the wave functions of the bigraded Toda hierarchy for general case, 
and prove a general result about the relation between the bigraded Toda hierarchy and the KP hierarchy, 
which is a generalization of~\cite[Theorem~1.1]{YZ25}.
In Section~\ref{section:proof}, we prove Theorems~\ref{conj} and~\ref{MatInt}, and 
discuss relation to topological recursion. 
In Appendix~\ref{appa} we perform experiments for MRs of the Drinfeld--Sokolov hierarchy associated to 
simple Lie algebras to see if any linear combination of those MRs could have rank~1 or other low ranks. 

\noindent {\bf Acknowledgements.}
We are grateful to Guido Carlet for several very helpful discussions.
A.~A. was supported by the Institute for Basic Science (IBS-R003-D1). 
D.~Y. was supported by NSFC 12371254 and CAS YSBR-032.
A.~A. gratefully acknowledges the hospitality of USTC in Hefei, where this project was initiated.

\noindent {\bf AI Declaration.} The work of this paper was done without the use of AI tools.

\section{The tau-structure of bigraded Toda hierarchy: matrix-resolvent method}
\label{section:MR}

In this section, we extend the MR method to the bigraded Toda hierarchy.

We first recall the definition of the bigraded Toda hierarchy~\cite{Carlet06}. Let $\mathcal A$ be the polynomial ring
\beq
\mathcal A:=\CC[u_{-(m_2-1)},\dots,u_{m_1-1},(u_{-m_2})^{\pm\frac1{m_2}},\log u_{-m_2}][\{u_{a,i}|a=-m_2,\dots,m_1-1,i\ge1\}],
\eeq
and $\widehat{\mathcal{A}}\coloneqq\mathcal{A}[[\e]]$.
Denote by $\p$ the derivation on $\mathcal{A}$ that satisfies $\p u_a=u_{a,1}$, $\p u_{a,i}=u_{a,i+1}$, for $a=-m_2,\dots,m_1-1$, $i\ge1$.
Let $L$ be the following difference operator:
\beq
L=\TT^{m_1}+u_{m_1-1}\TT^{m_1-1}+\dots+u_1\TT+u_0+u_{-1}\TT^{-1}+\dots+u_{-m_2}\TT^{-m_2},
\eeq
where $m_1,m_2\ge1$ are two given positive integers, and $\TT\coloneqq e^{\e\p}$.
Note that once we take $u_a$ as functions of~$x$, we will identify $\p$ with $\p/\p x$.
Then by~\cite[Theorem~3]{Carlet06}, there exist unique elements $L^{\frac1{m_1}}, L^{\frac1{m_2}}$ such that
\begin{align}\label{L1m}
&L^{\frac1{m_1}}=\TT+\sum_{i\le0}a_i\TT^i,\quad 
L^{\frac1{m_2}}=\sum_{i\ge-1}b_i\TT^i,\quad
a_i, b_i\in\widehat{\mathcal{A}},\\
&\left(L^{\frac1{m_1}}\right)^{m_1}=\left(L^{\frac1{m_2}}\right)^{m_2}=L.
\end{align}
For any difference operator of the form $A=\sum_{i\in\ZZ}a_i\TT^i$, $a_i\in\widehat{\mathcal A}$, the residue of $A$ is defined by ${\rm res} A:=a_0$.

A linear operator $D:\widehat{\mathcal A}\to\widehat{\mathcal A}$ is called a derivation on $\widehat{\mathcal A}$ if
\beq
D(fg)=D(f)g+f\,D(g),\quad \forall f,g\in\widehat{\mathcal A}.
\eeq
The derivation $D$ is called {\it{admissible}} if it commutes with $\p$.
Every admissible derivation is uniquely determined by the values $D(u_a)$, $a=-m_2,\dots,m_1-1$ and $D(\e)$.

The abstract bigraded Toda hierarchy is defined as a sequence of admissible derivations $D_{a,i}:\widehat{\mathcal A}\to\widehat{\mathcal A}$, $a=1,\dots,\ell-1$, $i\ge0$, via
$D_{a,i}(\e):=0$ and
\begin{align}
&\e D_{a,i}(L)=[(L^{i+q_a})_+,L],\quad a=1,\dots,m_1,\quad i\ge0,\label{BTH1}\\
&\e D_{a,i}(L)=-[(L^{i+q_a})_-,L],\quad a=m_1+1,\dots,\ell-1, \quad i\ge0,
\label{BTH2}
\end{align}
where $q_a$ is given by \eqref{qa}.
It is proved in~\cite{Carlet06} that the derivations $D_{a,i}$, $a=1,\dots,\ell-1$, $i\ge0$,  and $\p$ all commute.

If $u_{-m_2},\dots,u_{m_1-1}$ are taken as functions of $x$,
then $u_{a,i}=\frac{\p^i u_a}{\p x^i}$,
$\p=\frac{\p}{\p x}$ and the derivations $D_{a,i},$ $a=1,\dots,\ell-1$, $i\ge0$, lead to a hierarchy of evolutionary differential-difference equations, called the bigraded Toda hierarchy, given by 
\beq\label{BTH}
\frac{\p L}{\p S^a_i}=D_{a,i}(L).
\eeq

The commutativity of $D_{a,i}$ leads to that the flows of the bigraded Toda hierarchy all commute.
So we can solve \eqref{BTH1}--\eqref{BTH2} together, which yields solutions of the form $(u_a(x,\bS,\e))_{a=-m_2,\dots,m_1-1}$, where $\bS:=\{S^a_i \mid a=1,\dots,\ell-1, i\ge0\}$.
These solutions are in one-to-one correspondence with their initial values $(u_a(x,{\bf 0},\e))_{a=-m_2,\dots,m_1-1}$.

\subsection{Pre-wave functions}
Following~\cite[Appendix~A]{Y20}, we construct a ring that is suitable for defining pre-wave functions.
By a monic monomial $\alpha\in\mathcal A\setminus\CC$, we mean an element of the form
\beq\label{mono}
\alpha=(\log u_{-m_2})^{b_{-(m_2+1)}}(u_{-m_2})^{b_{-m_2}}\dots(u_{m_1-1})^{b_{m_1-1}} (u_{a_1,i_1})^{c_1}\dots(u_{a_k,i_k})^{c_k},
\eeq
where
$b_{-(m_2+1)}, b_{-(m_2-1)},\dots,b_{m_1-1}\in\ZZ_{\ge0}$, $b_{-m_2}\in\frac{1}{m_2}\ZZ$,
and
$k\ge0$, $a_1,\dots,a_k\in\{-m_2,\dots,m_1-1\}$, $i_1,\dots,i_k\ge1$, $c_1,\dots,c_k\ge1$,
and
at least one of $b_{m_1-1},\dots,b_{-m_2},b_{-(m_2+1)}$ and $k$ is nonzero.
We denote by $\mathcal A^0$ the $\CC$-linear space spaned by all monic monomials in $\mathcal A\setminus\CC$.
Then as $\CC$-linear space, $\mathcal A=\mathcal A^0\oplus\CC$.

For each monic monomial $\alpha\in \mathcal A\setminus\CC$, we associate a symbol $m_\alpha$.
Denote by $\mathcal{B}$ the polynomial ring
\beq
\mathcal{B}:=\CC[\{m_\alpha|\alpha \mbox{ is a monic monomial in } \mathcal A\setminus\CC\}]
\eeq
Define the action of $\p$ from $\mathcal{B}$ to $\mathcal A[\{m_\alpha|\alpha \mbox{ is a monic monomial in } \mathcal A\setminus\CC\}]$ by
\beq
\p(m_{\alpha_1}\cdots m_{\alpha_k})=\alpha_1 m_{\alpha_2}\cdots m_{\alpha_k}
+m_{\alpha_1}\alpha_2 m_{\alpha_3}\cdots m_{\alpha_k}
+\dots+m_{\alpha_1}\cdots m_{\alpha_{k-1}}\alpha_k,
\eeq
for $\alpha_1,\dots,\alpha_k$ being monic monomials in $\mathcal A\setminus\CC$, and by requiring it to be a linear operator.

For each monic monomial in $\mathcal A\setminus\CC$ written as~\eqref{mono}, we assume either $a_j>a_{j+1}$ or $a_j=a_{j+1}, i_j>i_{j+1}$ for all $j=1,\dots,k-1$.
Then it is called ``reduced" if $k=0$ or $c_1\ge2$ or there exist $a_0>a_1$ such that $b_{a_0}\neq0$.
Denote by $\mathcal{C}$ the polynomial ring
\beq
\mathcal{C}:=\mathcal A[\{m_\alpha|\alpha \mbox{ is a ``reduced" monic monomial in }\mathcal A\setminus \CC\}].
\eeq
Define the action of $\p$ on elements in $\mathcal{C}$ by requiring it to be a linear operator and satisfying Leibniz rule.
For each monic monomial $\alpha$, using the method of integration by parts, there exist unique $\beta\in\mathcal{A}^0$ and ``reduced" monic monomials $\beta_1,\dots,\beta_k$ such that
\beq
\alpha=\p(\beta)-c_1\beta_1-\dots-c_k\beta_k,
\eeq
where $c_1,\dots,c_k\in\CC$. 
For this $\alpha$, we then define
\beq
q_\alpha=\beta-c_1m_{\beta_1}-\dots-c_km_{\beta_k},
\eeq
so that $\p q_\alpha = \alpha$.

Denote by $p:\mathcal{B}\to\mathcal{C}$ the linear map mapping $m_{\alpha_1}\dots m_{\alpha_k}$ to $q_{\alpha_1}\cdots q_{\alpha_k}$.
Denote by $\mathcal{B}^0$ the image of $p$.
Clearly, $\mathcal A^0\subset\mathcal B^0$.
Finally, we define $\mathcal{I}: \mathcal{A}^0\to\mathcal{C}$ by
\beq
\mathcal I(c_1\alpha_1+\dots+c_k\alpha_k)=c_1q_{\alpha_1}+\dots+c_kq_{\alpha_k},
\eeq
for $\alpha_1,\dots,\alpha_k$ being distinct monic monomials and $c_1,\dots,c_k\in\CC$.

We define $\widetilde{\mathcal{A}}:=\mathcal C((\e))$ and define $\mathbb S:\widehat{\mathcal{A}}\setminus\CC[[\e]]\to\widetilde{\mathcal{A}}$ by $\mathbb S(\alpha)=\frac{\p}{e^{\e\p}-1}(\mathcal{I}(\alpha))$.
For each $\alpha\in\widehat{\mathcal{A}}\setminus\CC[[\e]]$, the preimage of $\TT-1$ in $\widetilde{\mathcal{A}}$ is $\mathbb S(\alpha)+\CC((\e))$.
By comparing the coefficient of the lowest power of $\e$, we find that if $\alpha\in\widetilde{\mathcal{A}}$, $c\in\CC$ satisfy $\TT(\alpha)=c\, \alpha$, then $c=1$ and $\alpha\in\CC((\e))$.
We extend the derivations $D_{a,i}$, $a=1,\dots,\ell-1$, $i\ge0$ to $\widetilde{\mathcal A}$ via
\beq
D_{a,i}(m_\alpha):=\mathcal I(D_{a,i}(\alpha)),\quad \forall m_\alpha\in\mathcal C.
\eeq
Then on $\widetilde{\mathcal A}$, these $D_{a,i}$ still commute.

Following~\cite{Carlet06,BW16} (cf.~\cite{Y20}), 
let
\beq\label{sigma}
\sigma:=-\frac{\p}{1-\TT^{-m_2}}(\mathcal I(\log\,u_{-m_2}))\in\widetilde{\mathcal{A}},
\eeq
and introduce
\begin{align}
&f_A(\lambda):=\lambda^{\frac x{m_1\e}}e^{\e^{-1}\sum_{a=1}^{m_1}\sum_{i\ge0}S^a_i\lambda^{i+q_a}},\\
&f_B(\lambda):=e^{-\sigma}\lambda^{-\frac x{m_2\e}}e^{-\e^{-1}\sum_{a=m_1+1}^{\ell-1}\sum_{i\ge0}S^a_i\lambda^{i+q_a}}.
\end{align}
According to~\cite{Carlet06, BW16} (cf.~\cite{Y20}), there exist elements $\psi_A(\lambda), \psi_B(\lambda)$ of the form
\begin{align}
\psi_A(\lambda)=f_A(\lambda)
\exp(\mathbb S(y_A(\lambda))),
\quad \psi_B(\lambda)=f_B(\lambda)
\exp(\mathbb S(y_B(\lambda))),
\label{wave_AB}
\end{align}
with $y_A(\lambda)\in\lambda^{-\frac1{m_1}}\cdot\widehat{\mathcal{A}}[[\lambda^{-\frac1{m_1}}]]$ and
$y_B(\lambda)\in\lambda^{-\frac1{m_2}}\cdot\widehat{\mathcal{A}}[[\lambda^{-\frac1{m_2}}]]$,
satisfying the following equations:
\begin{align}
L(\psi(\lambda))&=\lambda\psi(\lambda),\label{wave_eq}\\
\e D_{a,i}(\psi(\lambda))&=(L^{i+q_a})_+\psi(\lambda),\quad &a&=1,\dots,m_1, \,i\ge0,\label{wave-ddt1}\\
\e D_{a,i}(\psi(\lambda))&=-(L^{i+q_a})_-\psi(\lambda),\quad &a&=m_1+1,\dots,\ell-1, \,i\ge0.\label{wave-ddt2}
\end{align}
We call $\psi_A(\lambda)$ and $ \psi_B(\lambda)$ the {\it pre-wave functions} of $L$ of type A and of type B, respectively.

Following~\cite{BDY21} (cf.~\cite{Carlet06,FYZ23}), we define the extended gradation $\deg$ on ${\rm Mat}\left(\ell\times\ell,{\widetilde A}((\lambda^{-1}))\right)$ via
\begin{align}\label{degree}
&\deg u_i=m_1-i,\quad \deg\log u_{-m_2}=0,\\
&\deg \p=\deg \e=\deg\mathcal I=0,\quad \deg \lambda=m_1,\quad
\deg e_{ij}=i-j.
\end{align}
Similar to~\cite{Y20},  equation~\eqref{wave_eq} can be recast into the following equations:
\begin{align}
&\lambda e^{\frac{\TT^{m_1}-1}{\TT-1}(y_A(\lambda))}
+u_0+\sum_{\substack{a=-m_2,\dots,m_1-1\\a\neq0}}u_a\lambda^{\frac a{m_1}}
e^{\frac{\TT^{a}-1}{\TT-1}(y_A(\lambda))}=\lambda,
\\
&\lambda e^{\frac{\TT^{-m_2}-1}{\TT-1}(y_B(\lambda))}
+u_0
+e^{(1-\TT^{m_1})(\sigma)}\lambda^{-\frac {m_1}{m_2}}
e^{\frac{\TT^{m_1}-1}{\TT-1}(y_B(\lambda))}\\
&+\sum_{\substack{a=-(m_2-1),\dots,m_1-1\\a\neq0}}u_a e^{(1-\TT^a)(\sigma)}\lambda^{-\frac a{m_2}}
e^{\frac{\TT^a-1}{\TT-1}(y_B(\lambda))}
=\lambda.\nn
\end{align}
Write $y_A(\lambda)=\sum_{i\ge1}y_{A,i}\lambda^{-\frac i{m_1}}$, $y_B(\lambda)=\sum_{i\ge1}y_{B,i}\lambda^{-\frac i{m_2}}$, similar to~\cite[equations~(62)--(63)]{Y20}, we have for $k\ge0$,
\begin{align}\label{rec_phiA}
\frac{\TT^{m_1}-1}{\TT-1}&(y_{A,k+1})=
-\sum_{\substack{n_1,\dots,n_k\ge0\\\sum_{i=1}^k i n_i=k+1}}
\frac{\prod_{i=1}^k\left(\frac{\TT^{m_1}-1}{\TT-1}(y_{A,i})\right)^{n_i}}{\prod_{i=1}^k n_i!}-u_0\delta_{k,m_1-1}\\
&-\sum_{\substack{a=-m_2,\dots,m_1-1\\a\neq0}}
\sum_{\substack{n_1,\dots,n_{k+1-m_1+a}\ge0\\\sum_{i=1}^{k+1-m_1+a} i n_i=k+1-m_1+a}}
u_a
\frac{\prod_{i=1}^{k+1-m_1+a}\left(\frac{\TT^{a}-1}{\TT-1}(y_{A,i})\right)^{n_i}}{\prod_{i=1}^{k+1-m_1+a} n_i!},
\nn\\
\label{rec_phiB}
\frac{\TT^{-m_2}-1}{\TT-1}&(y_{B,k+1})=
-\sum_{\substack{n_1,\dots,n_k\ge0\\\sum_{i=1}^k i n_i=k+1}}
\frac{\prod_{i=1}^k\left(\frac{\TT^{-m_2}-1}{\TT-1}(y_{B,i})\right)^{n_i}}{\prod_{i=1}^k n_i!}-u_0\delta_{k,m_2-1}\\
&-\sum_{\substack{a=-(m_2-1),\dots,m_1\\a\neq0}}
\sum_{\substack{n_1,\dots,n_{k+1-m_2-a}\ge0\\\sum_{i=1}^{{k+1-m_2-a}} i n_i=k+1-m_2-a}}
u_a e^{(1-\TT^a)(\sigma)}
\frac{\prod_{i=1}^{k+1-m_2-a}\left(\frac{\TT^{a}-1}{\TT-1}(y_{B,i})\right)^{n_i}}{\prod_{i=1}^{k+1-m_2-a} n_i!}.\nn
\end{align}
Then we have $\deg y_{A,k}=k$, $\deg y_{B,k}=\frac{m_1 k}{m_2}$, $k\ge1$.
Let 
\beq\label{phi-2026}
\phi_A(\lambda):=\exp(\mathbb S(y_A(\lambda))),
\quad
 \phi_B(\lambda):=\exp(\mathbb S(y_B(\lambda))).
 \eeq
Then both $\phi_A(\lambda)$ and $\phi_B(\lambda)$ are homogenous of degree $0$ with respect to $\deg$.

Write $\underline{\psi}(\lambda):=(\TT^{m_1-1}\psi(\lambda),\dots,\TT^{-m_2}\psi(\lambda))^T$, then equation~\eqref{wave_eq} becomes
\beq\label{Psi-trans0}
\TT(\underline\psi(\lambda))=-U(\lambda)\underline\psi(\lambda),
\eeq
where
\beq
U(\lambda):=-\lambda e_{1,m_1}-\sum_{i=1}^{\ell-1}e_{i+1,i}+\sum_{j=1}^{\ell}u_{m_1-j}e_{1,j}.
\eeq
Introduce a matrix $\Psi(\lambda)=(\Psi(\lambda)_{i,j})_{i,j=1,\dots,\ell}$ by
\beq\label{Psi-cons}
\Psi(\lambda)_{i,j}\coloneqq\left\{
\begin{array}{ll}
\TT^{m_1-i}(\psi_A(e^{2\pi \sqrt{-1}(j-1)}\lambda)),&j=1,\dots,m_1,\\
\TT^{m_1-i}(\psi_B(e^{2\pi \sqrt{-1}(\ell-j)}\lambda)),&j=m_1+1,\dots,\ell,
\end{array}
\right.
\eeq
so that
\beq\label{Psi-trans1}
\TT (\Psi(\lambda))=-U(\lambda)\Psi(\lambda).
\eeq

To better understand the structure of $\Psi(\lambda)$, we introduce
 a matrix $\Phi(\lambda)=(\Phi(\lambda)_{i,j})_{i,j=1,\dots,\ell}$ by
\beq\label{Phi-cons}
\Phi(\lambda)_{i,j}\coloneqq\left\{
\begin{array}{ll}
\xi_{m_1}^{-i(j-1)}\lambda^{1-\frac{i}{m_1}}\TT^{m_1-i}(\phi_A(e^{2\pi \sqrt{-1}(j-1)}\lambda)),&j=1,\dots,m_1,\\
\xi_{m_2}^{(i-m_1)(\ell-j)}e^{(1-\TT^{m_1-i})(\sigma)}
\lambda^{\frac{i-m_1}{m_2}}
\TT^{m_1-i}(\phi_B(e^{2\pi \sqrt{-1}(\ell-j)}\lambda)),&j=m_1+1,\dots,\ell,
\end{array}
\right.
\eeq
where $\xi_m\coloneqq e^{\frac{2\pi\sqrt{-1}}{m}}$.
Then we have
\beq\label{Psi-decom}
\Psi(\lambda)=\Phi(\lambda)T(\lambda),
\eeq
where
\begin{align}
&T(\lambda):=\blueag\left(f_A(\lambda),\cdots , f_A(e^{2\pi\sqrt{-1}(m_1-1)}\lambda), f_B(e^{2\pi\sqrt{-1}(m_2-1)}\lambda),\cdots, f_B(\lambda)\right).
\end{align}

Let us show that $\Psi(\lambda)$ is invertible.
For this purpose we take the leading terms of $\Phi(\lambda)$ and use the Vandermonde determinant. We write
\beq\label{block}
\Phi(\lambda)=\begin{pmatrix}
A(\lambda)&B(\lambda)\\
C(\lambda)&D(\lambda)
\end{pmatrix},
\eeq
where $A(\lambda)\in{\rm Mat}\left(m_1\times m_1,\widetilde{\mathcal A}((\lambda^{-\frac1{m_1}}))\right)$,
$B(\lambda)\in{\rm Mat}\left(m_1\times m_2,\widetilde{\mathcal A}((\lambda^{-\frac1{m_2}}))\right)$,\\
$C(\lambda)\in{\rm Mat}\left(m_2\times m_1,\widetilde{\mathcal A}((\lambda^{-\frac1{m_1}}))\right)$,
$D(\lambda)\in{\rm Mat}\left(m_2\times m_2,\widetilde{\mathcal A}((\lambda^{-\frac1{m_2}}))\right)$.
Then
\begin{align}
&A(\lambda)_{ij}=\xi_{m_1}^{-i(j-1)}\lambda^{1-\frac i{m_1}}+O(\lambda^{1-\frac{i+1}{m_1}}),& i,j=1,\dots,m_1,\label{blockA}\\
&B(\lambda)_{ij}=e^{(1-\TT^{m_1-i})(\sigma)}\xi^{(i-m_1)(m_2-j)}_{m_2}\lambda^{\frac{i-m_1}{m_2}}+O(\lambda^{\frac{i-m_1-1}{m_2}}),& i=1,\dots,m_1,j=1,\dots, m_2,\label{blockB}\\
&C(\lambda)_{ij}=\xi_{m_1}^{-i(j-1)}\lambda^{-\frac i{m_1}}+O(\lambda^{-\frac{i+1}{m_1}}),&i=1,\dots,m_2,j=1,\dots, m_1,\label{blockC}\\
&D(\lambda)_{ij}=e^{(1-\TT^{-i})(\sigma)}\xi^{i(m_2-j)}_{m_2}\lambda^{\frac{i}{m_2}}+O(\lambda^{\frac{i-1}{m_2}}),&i,j=1,\dots,m_2,\label{blockD}
\end{align}
so $A(\lambda)$, which leading retm is proportional to the Vandermonde matrix, is invertible and $C(\lambda)A(\lambda)^{-1}=O(\lambda^{-\frac1{m_1}})$.
Then
$(D(\lambda)-C(\lambda)A(\lambda)^{-1}B(\lambda))_{ij}, i,j=1,\dots,m_2$ has the same leading term as $D(\lambda)_{ij}$, so $D(\lambda)-C(\lambda)A(\lambda)^{-1}B(\lambda)$ is invertible.
Then 
\begin{align}
\det(\Phi(\lambda))&=\det(A(\lambda))\det(D(\lambda)-C(\lambda)A(\lambda)^{-1}B(\lambda))\\
&=(-1)^{m_1-1}m_1^{\frac{m_1}2}m_2^{\frac {m_2}2}e^{\frac{\pi\sqrt{-1}}4\sum_{i=1}^2(m_i-1)(m_i+2)}
e^{(m_2-\sum_{i=1}^{m_2}\TT^{-i})(\sigma)}
\lambda^{\frac{\ell}{2}}(1+O(\lambda^{-\frac1{m_1m_2}}))
\neq0, \nn
\end{align}
therefore $\Phi(\lambda)$ is invertible.
It is easy to see that all diagonal elements of $T(\lambda)$ are nonzero, so $T(\lambda)$ is invertible.
Finally, we see that $\Psi(\lambda)$ is invertible.

We now compute $\Psi(\lambda)^{-1}$.
Noting that
\beq\label{Psiinv-trans0}
\TT( \Psi(\lambda)^{-1})=-\Psi(\lambda)^{-1}U(\lambda)^{-1},
\eeq
we have for $i=1,\dots,\ell$,
\begin{align}
&\TT(\Psi(\lambda)^{-1})_{i,1}=-\frac{(\Psi(\lambda)^{-1})_{i,\ell}}{u_{-m_2}},\label{Psiinv1}\\
&\TT(\Psi(\lambda)^{-1})_{i,j}=(\Psi(\lambda)^{-1})_{i,j-1}-u_{m_1+1-j}\frac{(\Psi(\lambda)^{-1})_{i,\ell}}{u_{-m_2}},
\quad j=2,\dots,m_1,m_1+2,\dots,\ell,\label{Psiinvj}\\
&\TT(\Psi(\lambda)^{-1})_{i,m_1+1}=(\Psi(\lambda)^{-1})_{i,m_1}+(\lambda-u_{0})\frac{(\Psi(\lambda)^{-1})_{i,\ell}}{u_{-m_2}}.\label{Psiinvm}
\end{align}
Set
\beq\label{psi*-defi}
\psi_A^*(\lambda)\coloneqq-\frac{(\Psi(\lambda)^{-1})_{1,\ell}}{u_{-m_2}},
\quad
\psi_B^*(\lambda)\coloneqq-\frac{(\Psi(\lambda)^{-1})_{\ell,\ell}}{u_{-m_2}}.
\eeq
We call $\psi_A^*(\lambda)$ and $\psi_B^*(\lambda)$ the {\it dual pre-wave functions}, which by \eqref{Psiinv1}--\eqref{Psiinvm} satisfy
\beq\label{wave-adjoint}
\left(\TT^{-m_1}+\TT^{1-m_1}\circ u_{m_1-1}+\dots+\TT^{m_2}\circ u_{-m_2}\right)\psi^*=\lambda\psi^*.
\eeq
Using~\eqref{Psi-decom}, \eqref{blockA}--\eqref{blockD} and the Vandermonde determinant, 
we can obtain
\beq\label{Psifr}
\psi^{*}_A(\lambda)=\frac{1}{m_1\lambda}
f_A(\lambda)^{-1}(1+O(\lambda^{-\frac1{m_1m_2}})),
\quad\psi^*_B(\lambda)=
-\frac1{m_2\lambda}
f_B(\lambda)^{-1}
(1+O(\lambda^{-\frac1{m_1m_2}})).
\eeq
Then from~\eqref{Phi-cons}, we notice that
\beq
\Phi(e^{2\pi i m_1}\lambda)=\Phi(\lambda)
\begin{pmatrix}
I_{m_1\times m_1}&0_{m_1\times m_2}\\
0_{m_2\times m_1}&C^{m_1}
\end{pmatrix},
\eeq
where $C:=\sum_{i=1}^{m_2-1}e_{i,i+1}+e_{m_2,1}$ is a $m_2\times m_2$ matrix.
So
\beq
\Phi(e^{2\pi i m_1}\lambda)^{-1}=
\begin{pmatrix}
I_{m_1\times m_1}&0_{m_1\times m_2}\\
0_{m_2\times m_1}&C^{-m_1}
\end{pmatrix}
\Phi(\lambda)^{-1}.
\eeq
Then elements in the first row of $\Phi(\lambda)^{-1}$ are formal series of $\lambda^{-\frac1{m_1}}$.
Therefore we can further specify~\eqref{Psifr},
\beq\label{dual_wave_A}
\psi^{*}_A(\lambda)=\frac{1}{m_1\lambda}
f_A(\lambda)^{-1}(1+O(\lambda^{-\frac1{m_1}})).
\eeq
Similarly, we obtain
\beq\label{dual_wave_B}
\psi^*_B(\lambda)=
-\frac1{m_2\lambda}
f_B(\lambda)^{-1}
(1+O(\lambda^{-\frac1{m_2}})).
\eeq

Equations~\eqref{Psiinv1}--\eqref{Psiinvm} imply that 
\begin{align}
&(\Psi(\lambda)^{-1})_{i,j} \label{Psiinv-cons}\\
&=\left\{
\begin{array}{lll}
\sum_{k=1}^{j}\TT^{-k}(u_{m_1-j+k}\psi^*_A(e^{2\pi \sqrt{-1}(i-1)}\lambda)),&i=1,\dots,m_1,&j=1,\dots,m_1,\\
-\sum_{k=0}^{\ell-j}\TT^{k}(u_{\ell-j-k-m_2}\psi^*_A(e^{2\pi\sqrt{-1}(i-1)}\lambda)),&i=1,\dots,m_1,&j=m_1+1,\dots,\ell\\
\sum_{k=1}^{j}\TT^{-k}(u_{m_1-j+k}\psi^*_B(e^{2\pi\sqrt{-1}(\ell-i)}\lambda)),&i=m_1+1,\dots,\ell,&j=1,\dots,m_1,\\
-\sum_{k=0}^{\ell-j}\TT^{k}(u_{\ell-j-k-m_2}\psi^*_B(e^{2\pi\sqrt{-1}(\ell-i)}\lambda)),&i=m_1+1,\dots,\ell,&j=m_1+1,\dots,\ell,
\end{array}
\right. \nn
\end{align}
where $u_{m_1}:=1$. 

\subsection{Matrix resolvents}
Following~\cite{DY17} (cf.~\cite{BDY16, BDY21, Y20}), an element $R(\lambda)$ in ${\rm Mat}\left(\ell\times \ell, \widehat{\mathcal{A}}((\lambda^{-1}))\right)$ is called a {\em matrix resolvent (MR) of $L$} if it satisfies the equation
\beq\label{MR-MR}
\TT (R(\lambda))U(\lambda)=U(\lambda)R(\lambda).
\eeq

Following~\cite{BDY16} (cf.~\cite{DY17, DYZ21, Y20}), we define
\beq\label{MR-defi}
R_a(\lambda):=\lambda^{q_a}\Psi(\lambda)P_a\Psi(\lambda)^{-1},\quad a=1,\dots,\ell-1,
\eeq
where
\beq\label{Pa}
P_a\coloneqq\left\{
\begin{array}{ll}
\blueag(1,\xi_{m_1}^a,\dots,\xi_{m_1}^{(m_1-1)a},0,\dots,0),&a=1,\dots,m_1,\\
-\blueag(0,\dots,0,\xi_{m_2}^{(m_2-1)(\ell-a)},\dots,\xi_{m_2}^{\ell-a},1),&a=m_1+1,\dots,\ell-1.\\
\end{array}\right.
\eeq
Here we recall that $\xi_m= e^{\frac{2\pi\sqrt{-1}}{m}}$.
From~\eqref{Psi-trans1} and~\eqref{Psiinv-trans0}, we see that these $R_a(\lambda)$, $a=1,\dots,\ell-1$, satisfy the equation~\eqref{MR-MR}.
We call $R_a(\lambda)$, $a=1,\dots,\ell-1$, {\it the basic matrix resolvents of~$L$}.

As a generalization of~\cite{DY17} (cf.~\cite{BDY21, FYZ23, Y20}), we have the following statement:
\begin{lemma}\label{unique}
There exist unique $\left(\widehat{R}_a(\lambda)\in {\rm Mat}\left(\ell\times\ell,\widehat{\mathcal{A}}((\lambda^{-1}))\right)\right)_{a=1,\dots,\ell-1}$ such that

(i) $\widehat R_a(\lambda)$ are solutions to~\eqref{MR-MR};

(ii) $\widehat R_a(\lambda)$ are homogeneous of degree $m_1q_a$ with respect to $\deg$;

(iii) $\widehat R_a(\lambda)=K_a\lambda+O(1)$, $a=1,\dots,\ell-1$,

where
$$ 
K_a\coloneqq
\left\{\begin{array}{ll}
\sum_{j=1}^{a} e_{j,m_1-a+j}, &a=1,\dots,m_1, \\
-\sum_{j=1}^{\ell-a} e^{(\TT^{-j}-\TT^{m_1-a-j})\sigma}e_{a+j,m_1+j},&a=m_1+1,\dots,\ell-1.
\end{array}\right.   
$$
\end{lemma}
\begin{proof}
Existence.
Note that, similar to, e.g.,~\cite{YZ25}, we have 
\begin{align}
(L^{i+q_a})_+=&(L^{i-1+q_a})_+\circ L+((L^{i-1+q_a})_-\circ L)_+-((L^{i-1+q_a})_+\circ L)_-,\label{trick}\\
=&(L^{i-2+q_a})_+\circ L^2+\left(((L^{i-2+q_a})_-\circ L)_+-((L^{i-2+q_a})_+\circ L)_-\right)\circ L\nn\\
&+((L^{i-1+q_a})_-\circ L)_+-((L^{i-1+q_a})_+\circ L)_-\nn\\
=&\cdots\nn\\
=&(L^{q_a})_+\circ L^i
+\sum_{j=1}^i\biggl(
\left((L^{j-1+q_a})_-\circ L\right)_+ - \left((L^{j-1+q_a})_+\circ L\right)_-
\biggr)\circ L^{i-j},\nn
\end{align} 
where $a=1,\dots,\ell-1$, $i\ge0$.
Denote by ${\Psi^{m_1}(\lambda)}$ the $m_1$-th row of $\Psi(\lambda)$.
By~\eqref{wave-ddt1}, \eqref{wave-ddt2} and~\eqref{trick}, we have
\beq\label{rdiff}
\e D_{a,i}(\Psi^{m_1}(\lambda))=(\lambda^i r_a(\lambda))_+\Psi(\lambda),
\quad a=1,\dots\ell-1, i\ge0,
\eeq
where $r_a(\lambda)=(r_{a,1}(\lambda),\dots,r_{a,\ell}(\lambda))$
with
\begin{align}\label{defi-rab}
r_{a,b}(\lambda)\coloneqq
&{\delta_{a,m_1}\delta_{b,m_1}\lambda}+{\rm res}\left(\left(\delta_{a< m_1}(L^{q_a})_+ - \delta_{a \ge m_1}(L^{q_a})_-\right)\circ\TT^{b-m_1}\right)\\
&+\sum_{j\ge1}{\rm res}\left(\left(\left((L^{j-1+q_a})_-\circ L\right)_+ - \left((L^{j-1+q_a})_+\circ L\right)_-\right)\circ\TT^{b-m_1}\right)\lambda^{-j}\in\widehat{\mathcal{A}}((\lambda^{-1})).\nn
\end{align}

Define $W^{[i]}(\lambda)$, $i\in\ZZ$, by the following recursion:
\beq
W^{[0]}(\lambda)=I_\ell,
\quad W^{[i]}(\lambda)=-\TT^{i-1}(U(\lambda))W^{[i-1]}(\lambda).
\eeq
Then we find that $W^{[i]}(\lambda)$, $i=-m_2,\dots,m_1-1$, depend on $\lambda$ linearly, and we have
\beq\label{Wa}
\TT^i(\Psi(\lambda))=W^{[i]}(\lambda)\Psi(\lambda),\quad i\in\ZZ.
\eeq
For $a=1,\dots,\ell-1$, we introduce
\begin{align}
&\widehat R_a(\lambda):=
\begin{pmatrix}
\TT^{m_1-1}(r_a(\lambda))W^{[m_1-1]}(\lambda)\\
\vdots
\\
\TT^{-m_2}(r_a(\lambda))W^{[-m_2]}(\lambda)
\end{pmatrix}
\in{\rm Mat}\left(\ell\times\ell,\widehat{\mathcal A}((\lambda^{-1}))\right),
\label{cons_Ra}\\
&Q_a(\lambda):=-
\begin{pmatrix}
\TT^{m_1-1}(r_a(\lambda))\p_\lambda (W^{[m_1-1]}(\lambda))\\
\vdots\\
\TT^{-m_2}(r_a(\lambda))\p_\lambda (W^{[-m_2]}(\lambda))\end{pmatrix}
-\delta_{a,m_1} I_\ell
\in{\rm Mat}\left(\ell\times\ell,\widehat{\mathcal A}[[\lambda^{-1}]]\right),
\end{align}

Following~\cite{DZ01,BDY16} (cf.~\cite{BDY21,DY17,FYZ23}), introduce the loop operators by
\beq
\nabla_a(\mu)\coloneqq\sum_{i\ge0}\frac1{\mu^{i+1}}D_{a,i},\quad a=1,\dots,\ell-1.
\eeq
Based on~\eqref{rdiff}, similar to~\cite{BDY21}, we have
\begin{align}
\e\nabla_a(\mu)(\Psi^{m_1}(\lambda))
&=-\sum_{i\ge0}\frac1{\mu^{i+1}}{\rm res}_{\rho=\infty}\frac{\rho^i r_a(\rho)}{\rho-\lambda}d\rho\cdot\Psi(\lambda)\label{loop_Psi_m1}\\
&=\frac{r_a(\mu)}{\mu-\lambda}\Psi(\lambda)-\delta_{a,m_1}\Psi^{m_1}(\lambda).\nn
\end{align}
Then from~\eqref{Wa}
we have
\beq\label{nablaPsihat}
\e\nabla_a(\mu)(\Psi(\lambda))=\biggl(\frac{\widehat R_a(\mu)}{\mu-\lambda}+Q_a(\mu)\biggr)\Psi(\lambda),\quad a=1,\dots,\ell-1. 
\eeq
Applying $\TT$ to both sides of this equation and multiplying by $\Psi(\lambda)^{-1}U(\lambda)$ from the right, we obtain
\beq
\TT(\widehat R_a(\mu))U(\lambda)=U(\lambda)\widehat R_a(\mu)
+(\mu-\lambda)\left(
\epsilon \nabla_a(\mu)(U(\lambda))
+\TT (Q_a(\mu))+U(\lambda)Q_a(\mu)
\right).
\eeq
Taking $\lambda=\mu$ we obtain that $\widehat R_a(\lambda)$ satisfies~(i).

Define a gradation $\overline{\deg}$ on the operator space $\{\sum_{i\in\ZZ}a_i\TT^i, a_i\in\widehat{\mathcal{A}}\}$ by $\overline{\deg}\,a_i:=\deg\, a_i$ and $\overline{\deg}\,\TT=1$, from~\cite[Theorem~3]{Carlet06}. Then $L^{\frac1{m_1}}$ and $L^{\frac1{m_2}}$ are homogenous of degree $1$ and $\frac{m_1}{m_2}$, respectively, with respect to $\overline{\deg}$. 
Then we have $r_{ab}(\lambda)$ is homogenous of degree $m_1q_a+b-m_1$ with respect to $\overline{\deg}$, therefore  $\widehat R_a(\lambda)$ satisfy~(ii).

From~\cite[Theorem~3]{Carlet06}, $b_{-1}=e^{(\TT-1)(\sigma)}$ in~\eqref{L1m}.
From the construction~\eqref{defi-rab}, \eqref{cons_Ra} we see that $\widehat R_a(\lambda)$ satisfy (iii).
So the above defined $\widehat R_a(\lambda)$, $a=1,\dots,\ell-1$, give the existence. 

Uniqueness.
Let $\widetilde R_a(\lambda)$, $a=1,\dots,\ell-1$, in ${\rm Mat}\left(\ell\times\ell,\widehat{\mathcal{A}}((\lambda^{-1}))\right)$ satisfying~(i), (ii), (iii). Let us consider the properties of $\Psi(\lambda)^{-1}\widetilde R_a(\lambda)\Psi(\lambda)$.
By~\eqref{Psi-trans0}, \eqref{Psiinv-trans0} and~\eqref{MR-MR}, we obtain $(\TT-1)\left(\Psi(\lambda)^{-1} \widetilde R_a(\lambda)\Psi(\lambda)\right)=0$.
From~\eqref{wave_AB}, \eqref{Psi-cons}, \eqref{dual_wave_A}--\eqref{Psiinv-cons}, we have
\begin{align}
&\left(\Psi(\lambda)^{-1}\widetilde  R_a(\lambda)\Psi(\lambda)\right)_{i,j} \\
&\in
\left\{
\begin{array}{ll}
\xi_{m_1}^{(j-i)\frac{x}{\e}}\cdot \widetilde{\mathcal{A}}((\lambda^{-\frac1{m_1}})),
&i,j=1,\dots,m_1,\\
\lambda^{-\frac{\ell x}{m_1m_2\e}}e^{2\pi\sqrt{-1}(\frac{1-i}{m_1}+\frac{\ell-j}{m_2})\frac x\e}e^{-\sigma}\cdot \widetilde{\mathcal{A}}((\lambda^{-\frac1{m_1m_2}})),
&i=1,\dots,m_1,
j=m_1+1,\dots,\ell,\\
\lambda^{\frac{\ell x}{m_1m_2\e}}e^{-2\pi\sqrt{-1}(\frac{1-i}{m_1}+\frac{\ell-j}{m_2})\frac x\e}e^{\sigma}\cdot \widetilde{\mathcal{A}}((\lambda^{-\frac1{m_1m_2}})),
&i=m_1+1,\dots,\ell,
j=1,\dots,m_1,\\
\xi_{m_2}^{(i-j)\frac{x}{\e}}\cdot \widetilde{\mathcal{A}}((\lambda^{-\frac1{m_2}})),
&i,j=m_1+1,\dots,\ell.
\end{array}
\right.\nn
\end{align}
For the case $i\le m_1, j>m_1$ and the case $i>m_1, j\le m_1$, by noticing the factor $\lambda^{\mp\frac{\ell x}{m_1m_2\e}}$ we find 
$\left(\Psi(\lambda)^{-1} \widetilde R_a(\lambda)\Psi(\lambda)\right)_{i,j}=0$.
For the other cases, 
we have $\left(\Psi(\lambda)^{-1}\widetilde R_a(\lambda)\Psi(\lambda)\right)_{i,j} =0$ when $i\neq j$, $\left(\Psi(\lambda)^{-1}\widetilde  R_a(\lambda)\Psi(\lambda)\right)_{i,i}\in\CC((\e))((\lambda^{-\frac1{m_1}}))$ when $1\le i\le m_1$, and $\left(\Psi(\lambda)^{-1} \widetilde R_a(\lambda)\Psi(\lambda)\right)_{i,i}\in\CC((\e))((\lambda^{-\frac1{m_2}}))$ when $m_1+1\le i\le\ell$.
Using (ii), (iii) and the fact that both $\phi_A(\lambda)$ and $\phi_B(\lambda)$ are homogenous of degree $0$ with respect to $\deg$,
we obtain 
\beq
\Psi(\lambda)^{-1}\widetilde R_a(\lambda)\Psi(\lambda)=\lambda^{q_a} P_a.
 \eeq
 The lemma is proved.
\end{proof}

The following statement easily follows from Lemma~\ref{unique}.
\begin{cor}
We have\footnote{We note that another concrete construction, similar to~\cite{BDY21, FYZ23}, to basic MRs for the general case $m_1,m_2\ge1$ was also considered recently by Ang Fu.}
\beq\label{RhatR}
R_a(\lambda)=\widehat R_a(\lambda),\quad a=1,\dots,\ell-1.
\eeq
In particular, $R_a(\lambda)\in {\rm Mat}(\ell\times \ell,\widehat{\mathcal{A}}((\lambda^{-1})))$.
\end{cor}

\begin{cor}
The following identity holds:
\beq\label{nablaPsi}
\e\nabla_a(\mu)(\Psi(\lambda))=\biggl(\frac{R_a(\mu)}{\mu-\lambda}+Q_a(\mu)\biggr)\Psi(\lambda),\quad a=1,\dots,\ell-1. 
\eeq
\end{cor}
\begin{proof}
Known~\eqref{RhatR}, we obtain this corrollary from~\eqref{nablaPsihat}.
\end{proof}
\begin{cor}\label{cor-tr}
The basic MRs $R_a(\lambda)$, $a=1,\dots,\ell-1$, satisfy
\begin{align}\label{Tr-MR}
\Tr  R_a(\lambda)&=m_1\lambda\delta_{a,m_1},\\
\Tr  R_a(\lambda) R_b(\lambda)&=m_1\lambda\delta_{a+b,m_1}+m_1\lambda^2\delta_{a,m_1}\delta_{b,m_1}+m_2\lambda\delta_{a+b,2\ell-m_2}.
\end{align}
\end{cor}
\begin{proof}
From~\eqref{MR-defi}, we have for $a,b=1,\dots,\ell-1$,
\begin{align}
&\Tr R_a(\lambda)=\Tr(\lambda^{q_a}\Psi(\lambda) P_a\Psi(\lambda)^{-1})
=\lambda^{q_a}\Tr P_a,\\
&\Tr R_a(\lambda)R_b(\lambda)=\Tr(\lambda^{q_a}\Psi(\lambda) P_a\Psi(\lambda)^{-1}
\lambda^{q_b}\Psi(\lambda) P_b\Psi(\lambda)^{-1})
=\lambda^{q_a+q_b}\Tr P_aP_b.
\end{align}
Recall~\eqref{Pa} that
\beq
P_a=\left\{
\begin{array}{ll}
\blueag(1,\xi_{m_1}^a,\dots,\xi_{m_1}^{(m_1-1)a},0,\dots,0),&a=1,\dots,m_1,\\
-\blueag(0,\dots,0,\xi_{m_2}^{(m_2-1)(\ell-a)},\dots,\xi_{m_2}^{\ell-a},1),&a=m_1+1,\dots,\ell-1.\\
\end{array}\right.
\eeq
Then we have
\beq
\Tr P_a=m_1\delta_{a,m_1},\quad a=1,\dots,\ell-1,
\eeq
and obtain the first identity in~\eqref{Tr-MR}.
We also have for $a,b=1,\dots,\ell-1$,
\beq
P_aP_b=\left\{
\begin{array}{ll}
\blueag(1,\xi_{m_1}^{a+b},\dots,\xi_{m_1}^{(m_1-1)(a+b)},0,\dots,0),&a,b=1,\dots,m_1,\\
\blueag(0,\dots,0,\xi_{m_2}^{(m_2-1)(2\ell-a-b)},\dots,\xi_{m_2}^{2\ell-a-b},1),&a,b=m_1+1,\dots,\ell-1,\\
\blueag(0,\dots,0),&\mbox{other cases}.
\end{array}
\right.
\eeq
The second identity follows from
\beq
\Tr P_aP_b=
m_1\delta_{a+b,m_1}+m_1\delta_{a,m_1}\delta_{b,m_1}+m_2\delta_{a+b,2\ell-m_2},\quad a,b=1,\dots,\ell-1.
\eeq
\end{proof}

\begin{cor}
The basic MRs $R_a(\lambda)$, $a=1,\dots,\ell-1$, satisfy
\begin{align}
R_a(\lambda)&=R_1(\lambda)^a,\quad &a&=1,\dots,m_1,\\
\delta_{a,m_1}\lambda I_\ell-R_a(\lambda)&=(-R_{\ell-1})^{\ell-a},\quad &a&=m_1,\dots,\ell-1.
\end{align}
\end{cor}
\begin{proof}
From~\eqref{Pa} we see that
\begin{align}
P_a&=P_1^a,\quad &a&=1,\dots,m_1,\\
\delta_{a,m_1} I_\ell-P_a&=(-P_{\ell-1})^{\ell-a},\quad &a&=m_1,\dots,\ell-1.
\end{align}
Then by~\eqref{MR-defi}, we finished the proof.
\end{proof}

\subsection{Tau-structure for the bigraded Toda hierarchy}
Recall~\cite{DY17,Y20}(cf.~\cite{FYZ23}) that a tau-structure for the bigraded Toda hierarchy 
is a family of elements $(\Omega_{a,i;b,j}, P_{a,i})_{a,b=1,\dots,\ell-1, i,j\ge0}$ in $\widehat{\mathcal A}$ satisfying the equations
\begin{align}
&\Omega_{a,i;b,j}=\Omega_{b,j;a,i},\quad
D_{c,k}(\Omega_{a,i;b,j})=D_{a,i}(\Omega_{c,k;b,j})\label{taustr-1}\\
&\p(\Omega_{a,i;b,j})=D_{a,i}(P_{b,j}),\label{taustr-2}\\
&\p(P_{a,i})=D_{a,i}\biggl(\frac{\e^2\p^2}{(\TT-1)(1-\TT^{-m_2})}(\log u_{-m_2})\biggr),\label{taustr-3}
\end{align}
where $a,b,c=1,\dots,\ell-1$, $i,j,k\ge0$.

The following proposition follows from the definition of $R_a(\lambda)$ and~\eqref{nablaPsi}.
\begin{prop}
For $a,b=1,\dots,\ell-1$,
\beq\label{nablaRa}
\e\nabla_a(\mu)(R_b(\lambda))=\frac{[R_a(\mu),R_b(\lambda)]}{\mu-\lambda}+[Q_a(\mu),R_b(\lambda)].
\eeq
\end{prop}
\begin{proof}
We know that for all $a=1,\dots,\ell-1$,
\begin{align}
0&=\e\nabla_a(\mu)(\Psi(\lambda)\Psi(\lambda)^{-1})\\
&=\e\nabla_a(\mu)(\Psi(\lambda))\Psi(\lambda)^{-1}+\Psi(\lambda)\e\nabla_a(\mu)(\Psi(\lambda)^{-1})\nn\\
&=\frac{R_a(\mu)}{\mu-\lambda}+Q_a(\mu)+\Psi(\lambda)\e\nabla_a(\mu)(\Psi(\lambda)^{-1}),\nn
\end{align}
where the last identity follows from~\eqref{nablaPsi}.
So we have
\beq
\e\nabla_a(\mu)(\Psi(\lambda)^{-1})=
-\Psi(\lambda)^{-1}\biggl(\frac{R_a(\mu)}{\mu-\lambda}+Q_a(\mu)\biggr),\quad a=1,\dots,\ell-1.
\eeq
Now using~\eqref{MR-defi}, we have for $a,b=1,\dots,\ell-1$,
\begin{align}
\e\nabla_a(\mu)(R_b(\lambda))
&=\e\nabla_a(\mu)(\lambda^{q_b}\Psi(\lambda)P_b\Psi(\lambda)^{-1})\\
&=\lambda^{q_b}\e\nabla_a(\mu)(\Psi(\lambda))P_b\Psi(\lambda)^{-1}
+\lambda^{q_b}\Psi(\lambda)P_b\e\nabla_a(\mu)(\Psi(\lambda)^{-1})\nn\\
&=\lambda^{q_b}\biggl(\frac{R_a(\mu)}{\mu-\lambda}+Q_a(\mu)\biggr)\Psi(\lambda)P_b\Psi(\lambda)^{-1}
-\lambda^{q_b}\Psi(\lambda)P_b\Psi(\lambda)^{-1}\biggl(\frac{R_a(\mu)}{\mu-\lambda}+Q_a(\mu)\biggr)\nn\\
&=\biggl[\frac{R_a(\mu)}{\mu-\lambda}+Q_a(\mu),R_b(\lambda)\biggr].\nn
\end{align}
\end{proof}

Motivated by~\cite{DY17, FYZ23, Y20}, we have the following definition:
\begin{defi}\label{taustr-O}
Introduce a collection of elements
$(\Omega_{a,i;b,j}, P_{a,i})$, $a,b=1,...,\ell-1$, $i,j\ge0$ in $\widehat{\mathcal{A}}$ by means of generating series as follows:
\begin{align}
&\sum_{i,j\ge0}\frac{\Omega_{a,i;b,j}}{\lambda^{i+1}\mu^{j+1}}=
\frac{\Tr R_a(\lambda)R_b(\mu)}{(\lambda-\mu)^2}
-\frac{q_a\lambda+q_b\mu}{(\lambda-\mu)^2}(m_1\delta_{a+b,m_1}+m_2\delta_{a+b,2\ell-m_2})
-\frac{m_1\lambda\mu}{(\lambda-\mu)^2}\delta_{a,m_1}\delta_{b,m_1},\label{2point}\\
&\delta_{a,m_1}+\sum_{i\ge0}\frac{1}{\lambda^{i+1}}\frac{\TT-1}{\e\p}(P_{a,i})=\TT(R_a(\lambda)_{m_1+1,1}),\label{1point}
\end{align}
where $a,b=1,\dots,\ell-1$.
\end{defi}
Following~\cite{BDY21}, let us prove $\Omega_{a,i;b,j}$, $a,b=1,\dots,\ell-1$, $i,j\ge0$, defined in~\eqref{2point} is well defined
by noting that 
\beq
R_b(\mu)=R_b(\lambda)+(\mu-\lambda)\frac{\p R_b(\lambda)}{\p \lambda}+(\mu-\lambda)^2\frac{\p}{\p \lambda}\biggl(\frac{R_b(\lambda)-R_b(\mu)}{\lambda-\mu}\biggr),
\eeq
 using Corollary~\ref{cor-tr},  and then obtaining
\begin{align}
\frac{\Tr \, R_a(\lambda)R_b(\mu)}{(\lambda-\mu)^2}
=&
\frac{m_1\lambda\delta_{a+b,m_1}+m_1\lambda^2\delta_{a,m_1}\delta_{b,m_1}+m_2\lambda\delta_{a+b,2\ell-m_2}}{(\lambda-\mu)^2}\\
&-\frac{\Tr ( R_a(\lambda)\frac{\p R_b(\lambda)}{\p \lambda})}{\lambda-\mu}+\Tr\biggl( R_a(\lambda)\frac{\p}{\p \lambda}\biggl(\frac{R_b(\lambda)-R_b(\mu)}{\lambda-\mu}\biggr)\biggr).\nn
\end{align}
Since $R_a(\lambda)=O(\lambda)$, $a=1,\dots,\ell-1$, the last term of the right-hand side on the above identity has the form of the left-hand side of~\eqref{2point}.
So it remains to prove
\beq
\frac{b\delta_{a+b,m_1}+m_1\lambda\delta_{a,m_1}\delta_{b,m_1}+(\ell-b)\delta_{a+b,2\ell-m_2}}{\lambda-\mu}
-\frac{\Tr( R_a(\lambda)\frac{\p R_b(\lambda)}{\p \lambda})}{\lambda-\mu}\nn
\eeq
has the form as the left-hand side of~\eqref{2point},
which from~\eqref{MR-defi}, is exactly $0$.

\begin{prop}\label{compatibility}
The system $(\Omega_{a,i;b,j}, P_{a,i})_{a,b=1,...,\ell-1, i,j\ge0}$ defined in~\eqref{2point}--\eqref{1point} is a tau-structure for the bigraded Toda hierarchy.
\end{prop}
\begin{proof}
Having~\eqref{nablaRa}, the proof is similar to that in~\cite{Y20}.
\end{proof}
Let $(u_a(x,\bS,\e))_{a=-m_2,\dots,m_1-1}$ be an arbitrary solution to the bigraded Toda hierarchy. Write $\Omega_{a,i;b,j}(x,\bS,\e)$ and $P_{a,i}(x,\bS,\e)$ the images of $\Omega_{a,i;b,j}$ and $P_{a,i}$ under the substitutions $u_{a,i}\mapsto \frac{\p^i u_a(x,\bS,\e)}{\p x^i}$, respectively.
Then there exist a function $\tau(x,\bS,\e)$ such that for $a,b=1,\dots,\ell-1$, $i,j\ge0$, 
\begin{align}
&\e^2\frac{\p^2\log\tau(x,\bS,\e)}{\p S^a_i\p S^b_j} = \Omega_{a,i;b,j}(x,\bS,\e),\label{taufun-1}\\
&\e^2\frac{\p^2\log\tau(x,\bS,\e)}{\p x\p S^a_i}=P_{a,i}(x,\bS,\e),\label{taufun-2}\\
&\e^2\frac{\p^2\log\tau(x,\bS,\e)}{\p x^2}=\frac{\e^2\p^2}{(\TT-1)(1-\TT^{-m_2})}(\log u_{-m_2}(x,\bS,\e)).\label{taufun-3}
\end{align}
We call $\tau(x,\bS,\e)$ the Dubrovin--Zhang-type tau-function of the solution $(u_a(x,\bS,\e))_{a=-m_2,\dots,m_1-1}$.

We introduce
\beq
\Omega_{a_1,i_1;\dots;a_k,i_k}\coloneqq\e^{k-2}D_{a_3,i_3}\circ\cdots\circ D_{a_k,i_k}(\Omega_{a_1,i_1;a_2,i_2}),
\eeq
where $k\ge2$, $i_1,\dots,i_k\ge0$, $a_1,\dots,a_k=1,\dots,\ell-1$.
\begin{prop}\label{npoint}
We have
\begin{align}
&\sum_{i_1,\dots,i_k\ge0}\frac{\Omega_{a_1,i_1;\dots;a_k,i_k}}{\prod_{j=1}^k\lambda_{j}^{i_j+1}}
=-\sum_{\rho\in S_k/C_k}\frac{\Tr R_{a_{\rho(1)}}(\lambda_{\rho(1)})\dots R_{a_{\rho(k)}}(\lambda_{\rho(k)})}
{\prod_{j=1}^k(\lambda_{\rho(j)}-\lambda_{\rho(j+1)})}\label{eq_npoint}\\
&-\biggl(\frac{m_1\lambda_1\lambda_2}{(\lambda_1-\lambda_2)^2}\delta_{a_1,m_1}\delta_{a_2,m_1}+\frac{q_{a_1}\lambda_1+q_{a_2}\lambda_2}{(\lambda_1-\lambda_2)^2}(m_1\delta_{a_1+a_2,m_1}+m_2\delta_{a_1+a_2,2\ell-m_2})\biggr)\delta_{k,2}.\nn
\end{align}
\end{prop}
\begin{proof}
Using~\eqref{nablaRa}, the proof is
similar to that in~\cite{BDY16, DY17}.
\end{proof}
When $m_1=m_2=1$, this proposition is proved in~\cite{DY17}, 
and when $m_2=1$, this proposition is proved in~\cite{FYZ23}.

\section{From bigraded Toda hierarchy to KP hierarchy}
\label{section:BTH-KP}

In this section, to construct a matrix model of Kontsevich type, we find a connection between the bigraded Toda hierarchy and the KP hierarchy.
A tau-function of Toda hierarchy is a KP tau-function~\cite{UT, YZ25}.
We generalize this result to the bigraded Toda hierarchy.

Let us first recall the time-independent wave functions for the bigraded Toda
lattice~\cite{Carlet06,CDZ04, DYZ21}.
For arbitrarily elements 
$(f_{-m_2}(x,\e), \dots, f_{m_1-1}(x,\e)) \in(\CC(x)((\e)))^{m_1+m_2}$, let $L_{\rm ini}$ denote the linear difference operator
 \begin{align*}
L_{\rm ini}=&\TT^{m_1}+\sum_{a=-m_2}^{m_1-1}f_{a}(x,\e)\TT^{a}.
\end{align*}
Denote
\beq
s(x,\e):= -(1-\TT^{-m_2})^{-1}(\log f_{-m_2}(x,\e)).
\eeq
The function $s(x,\e)$ is uniquely determined by $\log f_{-m_2}(x,\e)$ up to a constant. 
Below we fix a choice of the constant.
An element $\psi_A(x,\lambda,\e)=\lambda^\frac{x}{m_1\e}(1 + O(\lambda^{-\frac1{m_1}}))$ 
 is called a {\it wave function of type A} associated with 
$(f_a(x,\e))_{a=-m_2,\dots,m_1-1}$ 
if $L_{\rm ini} \psi_A(x,\lambda,\e)= \lambda\psi_A(x,\lambda,\e)$. 
An element 
$\psi_B(x,\lambda,\e)=e^{-s(x,\e)}\lambda^{-\frac x{m_2\e}}(1+O( \lambda^{-\frac1{m_2}}))$ 
is called a {\it wave function of type B} if 
$L_{\rm ini} \psi_B(x,\lambda,\e)= \lambda\psi_B(x,\lambda,\e)$. 
Clearly, 
the wave function of type A is uniquely determined by $(f_a(x,\e))_{a=-m_2,\dots,m_1-1}$ up to multiplying by a series of the form 
$G_A(\lambda,\e)=1+O(\lambda^{-\frac1{m_1}})\in\CC((\e))[[\lambda^{-\frac1{m_1}}]]$, and 
a wave function of type B is uniquely determined by $(f_a(x,\e))_{a=-m_2,\dots,m_1-1}$ up to multiplying by a series of the form 
$G_B(\lambda,\e)=1+O(\lambda^{-\frac1{m_2}})\in\CC((\e))[[\lambda^{-\frac1{m_2}}]]$.
Alternatively, wave functions of type A and type B
can be obtained by evaluating the pre-wave functions $\psi_A(\lambda)$ 
and $\psi_B(\lambda)$ at the initial values, where the integration constants shall be taken independently.

We define $\Psi(\lambda,x,\e)$ by~\eqref{Psi-cons} with $\psi_A(\lambda)$, $\psi_B(\lambda)$ replaced by $\psi_A(\lambda,x,\e)$, 
$\psi_B(\lambda,x,\e)$, respectively, and  
denote $R_a(\lambda,x,\e)$ as $R_a(\lambda)$ evaluated at $(f_b(x,\e))_{b=-m_2,\dots,m_1-1}$, 
$a=1,\dots,\ell-1$.
\begin{prop}
We have 
\beq\label{RaPsiconjid}
R_a(\lambda,x,\e)=\lambda^{q_a}\Psi(\lambda,x,\e)P_a\Psi(\lambda,x,\e)^{-1},\quad
a=1,\dots,\ell-1.
\eeq
\end{prop}
\begin{proof}
By using~\eqref{MR-defi}.
\end{proof}

We note that in terms of $\Psi$ the above-mentioned freedom of wave functions reads
$\Psi(\lambda,x,\e)\mapsto\Psi(\lambda,x,\e)G(\lambda,\e)$, which leaves the right-hand side of the identity~\eqref{RaPsiconjid} invariant. 
Here, $G(\lambda,\e)={\rm diag}(G_A(\lambda,\e), \dots,G_A(e^{2\pi\sqrt{-1}(m_1-1)}\lambda,\e),G_B(e^{2\pi\sqrt{-1}(m_2-1)}\lambda,\e),\dots,G_B(\lambda,\e))$.

An important observation is that the following two linear combinations of the matrices $P_a$
\beq\label{ob}
\sum_{a=1}^{m_1}P_a=\blueag(m_1,0,\dots,0)
\quad\mbox{and}\quad
I_{\ell}-\sum_{a=m_1}^{\ell-1}P_{a}=\blueag(0,\dots,0,m_2)
\eeq
are both of rank~$1$.

We write
\begin{align}
\Psi(\lambda,x,\e)&=\left(\Psi_1(\lambda,x,\e),\dots,\Psi_\ell(\lambda,x,\e)\right),\\
\det(\Psi(\lambda,x,\e))\Psi(\lambda,x,\e)^{-1}&=\left(\widehat\Psi^1(\lambda,x,\e)^T,\dots,\widehat\Psi^\ell(\lambda,x,\e)^T\right)^T.
\end{align}
Similar to~\cite{DYZ20} (cf.~\cite{DYZ21, Y20}), introduce
\begin{align}
&D_{\rm I}(z,w,x,\e):=\frac{\widehat\Psi^1(w^{m_1},x,\e)\Psi_1(z^{m_1},x,\e)}{z^{m_1}-w^{m_1}},\label{D1}\\
&D_{\rm II}(z,w,x,\e):=\frac{\widehat\Psi^\ell(z^{m_2},x,\e)\Psi_\ell(w^{m_2},x,\e)}{z^{m_2}-w^{m_2}},\\
&B_{\rm I}(z,w,x,\e):=\frac{w^{\frac x\e}}{z^{\frac x\e}}D_{\rm I}(z,w,x,\e)\frac{m_1w^{m_1-1}}{\det\Psi(w^{m_1},x,\e)},\label{B1}\\
&B_{\rm II}(z,w,x,\e):=\frac{w^{\frac x\e}}{z^{\frac x\e}}D_{\rm II}(z,w,x,\e)\frac{m_2z^{m_2}}{w\det\Psi(z^{m_2},x,\e)}.\label{B2}
\end{align}
We denote
\begin{align}
&\Phi_{\rm I}(z,x,\e):=z^{-\frac x\e}\Psi_1(z^{m_1},x,\e),\\
&\Phi_{\rm II}(w,x,\e):=e^{s(x,\e)}w^{\frac x\e-1}\Psi_\ell(w^{m_2},x,\e),\\
&\widehat\Phi_{\rm I}(w,x,\e):=\frac{m_1w^{\frac x\e+m_1-1}\widehat\Psi^1(w^{m_1},x,\e)}{\det\Psi(w^{m_1},x,\e)},\\
&\widehat\Phi_{\rm II}(z,x,\e):=\frac{m_2e^{-s(x,\e)}z^{m_2-\frac x\e}\widehat\Psi^\ell(z^{m_2},x,\e)}{\det\Psi(z^{m_2},x,\e)}.
\end{align}
Then $B_{\rm I}(z,w,x,\e)$, $B_{\rm II}(z,w,x,\e)$ can also be expressed as
\begin{align}
&B_{\rm I}(z,w,x,\e)=\frac{\widehat\Phi_{\rm I}(w,x,\e)\Phi_{\rm I}(z,x,\e)}{z^{m_1}-w^{m_1}},\label{B1-vector}\\
&B_{\rm II}(z,w,x,\e)=\frac{\widehat\Phi_{\rm II}(z,x,\e)\Phi_{\rm II}(w,x,\e)}{z^{m_2}-w^{m_2}}\label{B2-vector}.
\end{align}
The following proposition generalizes~\cite[(99)]{Y20} (cf.~\cite[Lemma~4.4]{YZ25}).
\begin{prop}\label{form-B}
 For $P=\mathrm{I}, \mathrm{II}$ $B_P(z,w,x,\e)$ has the following expansion:
\beq\label{affcor}
B_P(z,w,x,\e)=\frac1{z-w}+\sum_{i,j\ge0}\frac{A_{P,i,j}(x,\e)}{z^{j+1}w^{i+1}}.
\eeq
\end{prop}
\begin{proof}
Based on~\eqref{B1-vector}--\eqref{B2-vector}, the proof is similar to that of~\cite[Lemma~4.4]{YZ25}.
\end{proof}

For any tau-function $\tau(x,\bS,\e)$ of the bigraded Toda hierarchy let us consider two functions obtained by an affine-linear (non-invertible) change of variables
\beq
\label{tau-I}
\tau_{\rm I}(x,\bT,\e)\coloneqq \tau(x,\bS,\e)
\Big|_{S^a_i=\e \,T_{im_1+a}\delta_{a\le m_1}, \,a=1,\dots,\ell-1, \,i\ge0}
\eeq
and
\beq
\label{tau-II}
\tau_{\rm II}(x,{\mathbf{T}},\e)\coloneqq \tau(x,\bS,\e)\Big|_{S^a_i=\e \,T_{im_2+\ell-a}\delta_{a\ge m_1}, \,a=1,\dots,\ell-1, \,i\ge0},
\eeq 
where $\bT:=\{T_i\}_{i\ge1}$.

The following proposition generalizes~\cite[Corollary~1]{Y20} (cf.~\cite{DYZ20,DYZ21,YZ25}).
\begin{prop}\label{tau-B}
For any $k\ge2$, $P=\mathrm{I}, \mathrm{II}$, there holds that
\begin{multline}\label{npointAB}
\sum_{i_1,\dots,i_k\ge1}\prod_{j=1}^k\frac{1}{{z}_j^{i_j+1}}\frac{\p^k\log\tau_{P}(x,\bT,\e)}{\p  T_{i_1}\dots\p  T_{i_k}}\bigg|_{\bT=\bf{0}}\\
=(-1)^{k-1}\sum_{\rho\in S_k/C_k}
\prod_{i=1}^k B_{P}(z_{\rho(i)},z_{\rho(i+1)},x,\e)
-\frac{\delta_{k,2}}
{(z_1-z_2)^2 }.
\end{multline}
\end{prop}
\begin{proof}
By the observation \eqref{ob}, definition~\eqref{MR-defi} and Proposition~\ref{npoint}.
\end{proof}

These expressions can be interpreted as determinantal formulas for the KP hierarchy, namely, the right-hand-sides are the connected parts of determinants in the Wick theorem for the free fermions. 
More precisely, let $F(\bT)$ be a  formal power series of~$\bT$, and denote by 
$G_k(\xi_1,\dots,\xi_k)$, $k\ge1$, the following $k$-point function associated to~$F(\bT)$:
\beq\label{Gk-def}
G_k(\xi_1,\dots,\xi_k):= \sum_{i_1,\dots,i_k\ge1}\prod_{j=1}^k\frac1{\xi_j^{i_j+1}}\frac{\p^k F(\bT)}{\p T_{i_1}\dots\p T_{i_k}}\bigg|_{\bT=\mathbf{0}}.
\eeq
Recall from~\cite{Zhou15}, \cite[Lemma~3.1]{ABDKS25} and~\cite[Corollary~2.2]{YZ25} that
if there are $(A_{i,j})$ such that for all $k\ge2$, $G_k(\xi_1,\dots,\xi_k)$ have the form
\beq\label{KP-require}
G_k(\xi_1,\dots,\xi_k)
=(-1)^{k-1}\sum_{\rho\in S_k/C_k}
\prod_{i=1}^k B(\xi_{\rho(i)},\xi_{\rho(i+1)})
-\frac{\delta_{k,2}}{(\xi_1-\xi_2)^2 },
\eeq
where
\beq\label{B-def}
B(\xi,\eta)=\frac1{\xi-\eta}+\sum_{i,j\ge0}A_{i,j}\xi^{-j-1}\eta^{-i-1},
\eeq
then $e^{F(\bT)}$ is a tau function of the KP hierarchy. Let us also recall the well-known simple 
fact that multiplying by the exponential of an affine-linear function makes a KP tau-function another KP tau-function.

The following theorem generalizes \cite[Theorem~1.1]{YZ25}.
\begin{theorem}\label{BTH-KP}
If $\tau(x,\bS,\e)$ is a tau-function for the bigraded Toda hierarchy, then, for any $x$ and~$\e$, both $\tau_{\rm I}(x,\bT,\e)$ and $\tau_{\rm II}(x,\bT,\e)$
are KP tau-functions. 
\end{theorem}
\begin{proof}
By using Propositions~\ref{form-B} and~\ref{tau-B} as well as the above-mentioned criterion. 
\end{proof}

We note that Theorem~\ref{BTH-KP} could also be deduced from 
a reduction of the 2-Toda hierarchy~\cite{BCRR, T15, UT}.

Let us now give a brief review of the Sato theory~\cite{Sato} (cf., e.g.,~\cite{ABDKS25, BY17, SW, Zhou15}).
Denote 
\beq
H=H_+\oplus H_-,
\quad H_+=\CC[\lambda],
\quad H_-=\lambda^{-1}\CC[[\lambda^{-1}]].
\eeq
The Sato Grassmannian $\mathrm{Gr}$ consists of all closed
subspaces $V\subset H$ for which the projection
$\pi_+:V\to H_+$ is a Fredholm operator, i.e. both the kernel and the cokernel of $\pi_+$ should be finite-dimensional vector spaces. 
The big cell $\mathrm{Gr}^{(0)}_+$ consists of subspaces~$V$ for which $\pi_+$ is an isomorphism.
A point $V\in\mathrm{Gr}^{(0)}_+$ can be represented
by a basis $(f_j(\lambda)=\lambda^j(1+O(\lambda^{-1})))_{j\geq0}$,
$$
V={\rm Span}_{\CC}\{f_j(\lambda) \,|\, j\ge0\}.
$$
Write $f_j(\lambda)=\sum_{i\in\ZZ}f_{i,j}\lambda^i$,
which gives a matrix $(f_{i,j})$.
An important choice of basis is a unique one given by 
$(\lambda^l+\sum_{k=0}^{\infty}
A_{k,l}\lambda^{-k-1})_{l\ge0}$,
where $A_{k,l}$ are called 
 {\it affine coordinates}~\cite{T1} of~$V$.
The Sato theory establishes a correspondence between elements $V\in \mathrm{Gr}^{(0)}_+$ and KP tau-functions $\tau_V\big|_{\bf p = \bf 0}=1$, by
\beq
\tau_V:=\sum_{\mu\in\mathcal{P}}c_\mu s_\mu({\bf p}),
\eeq
where $\mathcal{P}$ is the set of partitions including an empty one, ${\bf p}=(p_1,p_2,\dots)$ with $p_k=k T_k$, 
and 
\beq
c_\mu:=(-1)^{b_1+\dots+b_d}{\rm det}_{1\le i,j\le d}(A_{a_i,b_j}).
\eeq
Here we use the Frobenius notation of~$\mu$, i.e., $\mu=(a_1,\dots,a_d|b_1,\dots,b_d)$.

By using the Sato theory, let us give more details about the above constructions of KP tau-functions in Theorem~\ref{BTH-KP}. 
For $P={\rm I}, {\rm II}$, based on Proposition~\ref{form-B}, we define a point $\widetilde V_P$ 
in Sato's Grassmannian by assigning $A_{P, i,j}$ as the affine coordinates. 
Then, for any $k\ge2$, the $k$-point function associated to $\log  \tau_{\widetilde V_P}$ coincides with that of $\log \tau_P$.
\begin{remark}
Similar to~\cite{DYZ20, Y20}, the freedom $\psi_A(\lambda,x,\e)\mapsto\psi_A(\lambda,x,\e)G_A(\lambda,\e)$, $\psi_B(\lambda,x,\e)\mapsto\psi_B(\lambda,x,\e)G_B(\lambda,\e)$ induces
\beq\label{gaugef}
B_{\rm I}(z,w,x,\e)\to B_{\rm I}(z,w,x,\e)\frac{G_A(z^{m_1},\e)}{G_A(w^{m_1},\e)},
\quad
B_{\rm II}(z,w,x,\e)\to B_{\rm II}(z,w,x,\e)\frac{G_B(w^{m_2},\e)}{G_B(z^{m_2},\e)},
\eeq
which keeps the right-hand side of~\eqref{npointAB} invariant but may affect the one point functions with $k=1$.
\end{remark}

Denote 
\beq\label{defi-phi-ev}
\phi_A(\lambda,x,\e):=\lambda^{-\frac x{m_1\e}}\psi_A(\lambda,x,\e),\quad 
\phi_B(\lambda,x,\e):=\lambda^{\frac x{m_2\e}}e^{s(x,\e)}\psi_B(\lambda,x,\e),
\eeq
\beq
\psi_A^*(\lambda,x,\e)\coloneqq-\frac{(\Psi(\lambda,x,\e)^{-1})_{1,\ell}}{f_{-m_2}(x,\e)},
\quad
\psi_B^*(\lambda,x,\e)\coloneqq-\frac{(\Psi(\lambda,x,\e)^{-1})_{\ell,\ell}}{f_{-m_2}(x,\e)},
\eeq
and
\begin{align}
&\phi^*_{A}(\lambda,x,\e)\coloneqq m_1\lambda^{1+\frac x{m_1\e}}\psi_A^*(\lambda,x,\e),\label{PhiI}\\
&\phi^*_{B}(\lambda,x,\e)\coloneqq -m_2\lambda^{1-\frac x{m_2\e}}e^{-s(x,\e)}\psi_B^*(\lambda,x,\e).\label{PhiII*}
\end{align}
We call $\psi_A^*(\lambda,x,\e)$ and $\psi_B^*(\lambda,x,\e)$ the {\it initial dual wave functions}. 
\begin{lemma}\label{lemma-basis}
We have
\begin{align}\label{basis}
B_{\rm I}(z,w,x,\e)=\sum_{i\ge1}{w^{i-1}\phi^*_{A}(w^{m_1},x-i\e,\e)z^{-i}\phi_{A}(z^{m_1},x-i\e,\e),}\\
B_{\rm II}(z,w,x,\e)=\sum_{i\ge1}{w^{i-1}\phi_{B}(w^{m_2},x-i\e,\e)z^{-i}\phi^*_{B}(z^{m_2},x-i\e,\e).}\label{basis2}
\end{align}
\end{lemma}
\begin{proof}
Using~\eqref{Psi-trans1} and~\eqref{Psiinv-trans0}, we have for $i\ge1$,
\begin{align}\label{diff-psipsi*A}
&(\TT^{1-i}-\TT^{-i})\left(\det(\Psi(\mu,x,\e))^{-1}\widehat\Psi^1(\mu,x,\e)\Psi_{1}(\lambda,x,\e)\right)\\
=&\TT^{-i}\left(\det(\Psi(\mu,x,\e))^{-1}\widehat\Psi^1(\mu,x,\e)U(\mu,x,\e)^{-1}\left(U(\lambda,x,\e)-U(\mu,x,\e)\right)\Psi_1(\lambda,x,\e)\right)\nn\\
=&\TT^{-i}\left(\frac{\mu-\lambda}{u_{-m_2}}\det(\Psi(\mu,x,\e))^{-1}\widehat\Psi^1(\mu,x,\e)e_{\ell,m_1}\Psi_1(\lambda,x,\e)\right)\nn\\
=&(\lambda-\mu)\TT^{-i}\left(\psi^*_A(\mu,x,\e)\psi_A(\lambda,x,\e)\right),\nn
\end{align}
and similarly,
\beq(\TT^{1-i}-\TT^{-i})\left(\det(\Psi(\mu,x,\e))^{-1}\widehat\Psi^\ell(\mu,x,\e)\Psi_{\ell}(\lambda,x,\e)\right)
=(\lambda-\mu)\TT^{-i}\left(\psi^*_B(\mu,x,\e)\psi_B(\lambda,x,\e)\right).
\eeq
Then summing over $i$ for $i\ge1$ on both sides, we obtain
\begin{align}
&\det(\Psi(\mu,x,\e))^{-1}\widehat\Psi^1(\mu,x,\e)\Psi_1(\lambda,x,\e)=(\lambda-\mu)\sum_{i\ge1}\psi^*_A(\mu,x-i\e,\e)\psi_A(\lambda,x-i\e,\e),\label{rc1}\\
&\det(\Psi(\mu,x,\e))^{-1}\widehat\Psi^\ell(\mu,x,\e)\Psi_\ell(\lambda,x,\e)=(\lambda-\mu)\sum_{i\ge1}\psi^*_B(\mu,x-i\e,\e)\psi_B(\lambda,x-i\e,\e).\label{rc2}
\end{align}
In~\eqref{rc1}, we replace $(\lambda,\mu)$ by $(w^{m_1},z^{m_1})$ and multiply $m_1w^{\frac x\e +m_1-1}z^{-\frac x\e}$ on both sides, which yelds ~\eqref{basis}.
In~\eqref{rc2}, we replace $(\lambda,\mu)$ by $(z^{m_2},w^{m_2})$ and multiply $m_2w^{\frac x\e-1}z^{m_2-\frac x\e}$ on both sides, then we obtain~\eqref{basis2}.
\end{proof}
Lemma~\ref{lemma-basis} tells us that 
\begin{align}
& \widetilde V_{\rm I}={\rm Span}\{w^{i-1}\phi_A^*(w^{m_1},x-i\e,\e)\, | \, i\ge1\},\label{Sato-basis1}\\
& \widetilde V_{\rm II}={\rm Span}\{w^{i-1}\phi_B(w^{m_2},x-i\e,\e)\, | \, i\ge1\}.\label{Sato-basis2}
\end{align}
The first vectors give the {\em principal specialisation} of the tau functions
\beq\label{principal}
\tau_{\widetilde V_{\rm I}}\big|_{T_i=\frac{1}{i}z^{-i}, i\ge1}=\phi_{A}^*(z^{m_1},x-\e,\e),
\quad
\tau_{\widetilde V_{\rm II}}\big|_{T_i=\frac{1}{i}z^{-i}, i\ge1}=\phi_{B}(z^{m_2},x-\e,\e).
\eeq

\section{Proofs of Theorem~\ref{conj} and Theorem~\ref{MatInt}}\label{section:proof}
In this section, we prove Theorem~\ref{conj} and Theorem~\ref{MatInt}. 
 Let 
\beq\label{BTHtime}
t^a_i=\left(m_1\delta_{a<m_1}+\delta_{a,m_1}+m_2\delta_{a>m_1}\right)(q_a)_{i+1} S^a_i,\quad a=1,\dots,\ell-1,\quad i\ge0.
\eeq
According to Milanov--Tseng~\cite{MT08} and Carlet--van de Leur~\cite{CL13}, the partition function of GW invariants of $\mathbb{P}^1_{m_1,m_2}$,
\beq\label{tau-P1orb}
Z_{m_1,m_2}\big|_{t^0_i=x\delta_{i,0}, \,t^a_i=(m_1\delta_{a<m_1}+\delta_{a,m_1}+m_2\delta_{a>m_1})(q_a)_{i+1}S^{a}_{i}, \,a=1,\dots, \ell-1, \,i\ge0}
\eeq
 is a tau-function of the bigraded Toda hierarchy.

\subsection{Time-independent wave functions for $\mathbb{P}^1_{m_1,m_2}$ and the proofs}
Based on~\eqref{string}, it is shown~\cite{DY17, DYZ20, HY25} that the initial data associated to the 
partition function $Z_{m_1,m_2}$ is given by
\begin{align}
&u^{\mathbb{P}^1_{m_1,m_2}}_0(x,\e)=x+\frac{\e}{2},\quad 
u^{\mathbb{P}^1_{m_1,m_2}}_{-m_2}(x,\e)=1,\label{P1orb1}\\
&u^{\mathbb{P}^1_{m_1,m_2}}_a(x,\e)=0, \quad a=-m_2+1,\dots,-1,1,\dots,m_1-1.\label{P1orb2}
\end{align}
In other words, the initial Lax operator is given by
\beq\label{Laxiniorbip1}
L_{\rm ini}^{\mathbb{P}^1_{m_1,m_2}}=\TT^{m_1}+\left(x+\frac\e2\right)+\TT^{-m_2}.
\eeq
The wave function and the dual wave function satisfy the equations
\begin{align}\label{qsc1}
\left(\TT^{m_1}+\left(x+\frac\e2\right)+\TT^{-m_2}\right)\psi^{\mathbb{P}^1_{m_1,m_2}}&=\lambda\psi^{\mathbb{P}^1_{m_1,m_2}},\\
\label{qsc2}
\left(\TT^{-m_1}+\left(x+\frac\e2\right)+\TT^{m_2}\right)\psi^{*,\mathbb{P}^1_{m_1,m_2}}&=\lambda\psi^{*,\mathbb{P}^1_{m_1,m_2}}.
\end{align}
These equations can be interpreted as the \emph{quantum spectral curve equations} for the GW invariants of $\mathbb{P}^1_{m_1,m_2}$.

Following the concept of bispectrality~\cite{DYZ23} (cf.~\cite{DYZ21}),
we can solve equation~\eqref{qsc1}. Note that bispectrality plays the role of fixing the freedom of wave functions.
Put $z=\frac{\lambda-x}{\e}$ and $s=\frac1\e$, 
then equation~\eqref{qsc1} can be recast into the following equation:
\beq
\widehat{\psi}(z-m_1)-\frac1s\left(z-\frac12\right)\widehat{\psi}(z)+\widehat{\psi}(z+m_2)=0.
\eeq
By~\cite[Proposition~3]{HY25}, this equation has solutions $\widehat\psi_A(z,s)$, $\widehat\psi_B(z,s)$ given by
\begin{align}
\widehat\psi_A(z,s)&:=\left(\frac s{m_1}\right)^{\frac {z-\frac12}{m_1}}\sum_{j\ge0}\frac{(-1)^j s^{\frac{\ell}{m_1}j}}{{m_1}^{\frac {m_2}{m_1}j}m_2^j j!}\frac1{\Gamma\left(\frac{z-\frac12+m_2 j}{m_1}+1\right)},\label{hatpsiA}
\\
\widehat\psi_B(z,s)&:=\left(\frac{s}{m_2}\right)^{-\frac{z-\frac12}{m_2}}\sum_{j\ge0}\frac{s^{\frac{\ell}{m_2}j}}{m_1^j m_2^{\frac{m_1}{m_2}j}j!}\Gamma\left(\frac{z-\frac12-m_1j}{m_2}\right).\label{hatpsiB}
\end{align}
Their asymptotic expansions have the form
\begin{align}
&\widehat\psi_A(z,s)=\sqrt{\frac{m_1}{2\pi z}}e^{\frac{z}{m_1}}\left(\frac{s}{z}\right)^{\frac{z-1/2}{m_1}}(1+O(z^{-\frac1{m_1}}))
\in z^{-\frac12}\left(\frac{es}{z}\right)^{\frac {z-1/2}{m_1}} \cdot \CC\left(s^{\frac1{m_1}}\right)\left[\left[z^{-\frac1{m_1}}\right]\right], \label{mod1}\\
&\widehat\psi_B(z,s)=\sqrt{\frac{2\pi m_2}{z}}e^{-\frac{z}{m_2}}\left(\frac{s}{z}\right)^{\frac{1/2-z}{m_2}}(1+O(z^{-\frac{1}{m_2}}))
\in z^{-\frac12}\left(\frac{es}{z}\right)^{\frac {1/2-z}{m_2}}\cdot \CC\left(s^{\frac1{m_2}}\right)\left[\left[z^{-\frac1{m_2}}\right]\right].\label{mod2}
\end{align}
Following~\cite{DYZ23}, let
\begin{align}\label{coef1}
\alpha_A(\lambda,\e)&=\sqrt{\frac{2\pi}{m_1\e}}\lambda^{\frac12-\frac1{2m_1}+\frac{\lambda}{m_1\e}}e^{-\frac\lambda{m_1\e}},\\
\alpha_B(\lambda,\e)&=\frac1{\sqrt{2\pi m_2\e}}\lambda^{\frac12+\frac1{2m_2}-\frac{\lambda}{m_2\e}}e^{\frac\lambda{m_2\e}}.
\label{coef2}
\end{align}
\begin{lemma}\label{Lemma3}
The formal functions 
\begin{align}
&\psi_{A}^{\mathbb{P}^1_{m_1,m_2}}(\lambda,x,\e):=\alpha_A(\lambda,\e)\widehat\psi_A\left(\frac{\lambda-x}{\e},\frac1\e\right),\label{bispA}\\
&\psi_{B}^{\mathbb{P}^1_{m_1,m_2}}(\lambda,x,\e):=\alpha_B(\lambda,\e)\widehat\psi_B\left(\frac{\lambda-x}{\e},\frac1\e\right),\label{bispB}
\end{align}
are wave functions of \eqref{Laxiniorbip1} of type A and type B respectively.
\end{lemma}
\begin{proof}
By direct verification.
\end{proof}
By \eqref{hatpsiA}--\eqref{hatpsiB} the wave functions~$\psi_{A}^{\mathbb{P}^1_{m_1,m_2}}$ and $\psi_{B}^{\mathbb{P}^1_{m_1,m_2}}$ can be given by
\begin{align}
&\psi_{A}^{\mathbb{P}^1_{m_1,m_2}}(\lambda,x,\e)=
\sqrt{2\pi}
\frac{\lambda^{\frac12-\frac1{2m_1}+\frac{\lambda}{m_1\e}}
e^{-\frac{\lambda}{m_1\e}}}
{(m_1\e)^{\frac{\lambda-x}{m_1\e}+\frac12-\frac1{2m_1}}}\sum_{j\ge0}\frac{(-1)^j\e^{-\frac{\ell}{m_1}j}}{m_1^{\frac {m_2j}{m_1}}m_2^j j!\Gamma\left(\frac{\frac{\lambda-x}{\e}-\frac12+m_2j}{m_1}+1\right)},
\label{P1psiA}\\
&\psi_{B}^{\mathbb{P}^1_{m_1,m_2}}(\lambda,x,\e)=
\frac1{\sqrt{2\pi}}
\frac{\lambda^{\frac12+\frac1{2m_2}-\frac\lambda{m_2\e}}
e^{\frac\lambda{m_2\e}}}
{(m_2\e)^{\frac {x-\lambda}{m_2\e}+\frac12+\frac{1}{2m_2}}}
\sum_{j\ge0}\frac{\e^{-\frac{\ell}{m_2}j}}{m_1^jm_2^{\frac{m_1j}{m_2}}j!}
\Gamma\left(\frac{\frac{\lambda-x}{\e}-\frac12-m_1 j}{m_2}\right).
\label{P1psiB}
\end{align}
Denote by $\Psi^{\mathbb{P}^1_{m_1,m_2}}(\lambda,x,\e)$ the matrix defined by~\eqref{Psi-cons} with $\psi_A(\lambda)$ and $\psi_B(\lambda)$ being replaced by $\psi^{\mathbb{P}^1_{m_1,m_2}}_{A}(\lambda,x,\e)$ and $\psi^{\mathbb{P}^1_{m_1,m_2}}_{B}(\lambda,x,\e)$ respectively.
By direct computations we have
\begin{align}
&\psi_{A}^{*,\mathbb{P}^1_{m_1,m_2}}(\lambda,x,\e)=\frac{1}{m_1\lambda}\psi_{B}^{\mathbb{P}^1_{m_2,m_1}}(\lambda,x,\e),
\label{P1psiA*}\\
&\psi_{B}^{*,\mathbb{P}^1_{m_1,m_2}}(\lambda,x,\e)=-\frac{1}{m_2\lambda}\psi_{A}^{\mathbb{P}^1_{m_2,m_1}}(\lambda,x,\e)\label{P1psiB*}.
\end{align}
Here $\psi_{A}^{*,\mathbb{P}^1_{m_1,m_2}}(\lambda,x,\e)$, $\psi_{B}^{*,\mathbb{P}^1_{m_1,m_2}}(\lambda,x,\e)$ are 
 defined by~\eqref{psi*-defi} with $\Psi$ being replaced by $\Psi^{\mathbb{P}^1_{m_1,m_2}}$ respectively.
 
Denote by 
$\phi_A^{\mathbb{P}^1_{m_1,m_2}}(\lambda,x,\e)$ and 
$\phi_B^{\mathbb{P}^1_{m_1,m_2}}(\lambda,x,\e)$
the functions determined by the bispectral choice of wave functions $\psi_{A}^{\mathbb{P}^1_{m_1,m_2}}(\lambda,x,\e)$ and 
$\psi_B^{\mathbb{P}^1_{m_1,m_2}}(\lambda,x,\e)$ (cf.~\eqref{defi-phi-ev}), respectively.
Similarly, we have $\phi^{*,\mathbb{P}^1_{m_1,m_2}}_{A}(\lambda,x,\e)$ and $\phi^{*,\mathbb{P}^1_{m_1,m_2}}_{B}(\lambda,x,\e)$.
According to~\eqref{principal}, we know that 
\beq\label{principal-P1orb}
\tau_{\widetilde V^{\mathbb{P}^1_{m_1,m_2}}_{\rm I}}\big|_{T_i=\frac{1}{iz^i}, i\ge1}=\phi_{A}^{*,\mathbb{P}^1_{m_1,m_2}}(z^{m_1},x-\e,\e),
\quad
\tau_{\widetilde V^{\mathbb{P}^1_{m_1,m_2}}_{\rm II}}\big|_{T_i=\frac{1}{iz^i}, i\ge1}=\phi^{\mathbb{P}^1_{m_1,m_2}}_{B}(z^{m_2},x-\e,\e),
\eeq
where
\begin{align}
&\widetilde V^{\mathbb{P}^1_{m_1,m_2}}_{\rm I}=
{\rm Span}\bigl\{w^{i-1}\phi^{*,\mathbb{P}^1_{m_1,m_2}}_{A}(w^{m_1},x-i\e,\e) \, | \, i\ge1 \bigr\},\label{basis-P1orb1}\\
&\widetilde V^{\mathbb{P}^1_{m_1,m_2}}_{\rm II}=
{\rm Span}\bigl\{w^{i-1}\phi^{\mathbb{P}^1_{m_1,m_2}}_{B}(w^{m_2},x-i\e,\e) \, | \, i\ge1 \bigr\}.\label{basis-P1orb2}
\end{align}
The following lemma generalizes~\eqref{principal-P1orb}.
\begin{lemma}\label{cor_det}
In the Miwa parametrization,  we have
\begin{align}
\tau_{\widetilde V^{\mathbb{P}^1_{m_1,m_2}}_{\rm I}}\Big|_{T_i=\frac{1}{i}\Tr\Lambda^{-i}, i\ge1}
=\frac{\det_{1\le i,j\le N}\left(\lambda_j^{i-1}\phi_{A}^{*,\mathbb{P}^1_{m_1,m_2}}(\lambda_j^{m_1},x-i\e,\e)\right)}{\det_{1\le i,j\le N}\lambda_j^{i-1}},\label{det_Z1}\\
\tau_{\widetilde V^{\mathbb{P}^1_{m_1,m_2}}_{\rm II}}\Big|_{T_i=\frac{1}{i}\Tr\Lambda^{-i}, i\ge1}
=\frac{\det_{1\le i,j\le N}\left(\lambda_j^{i-1}\phi_{B}^{\mathbb{P}^1_{m_1,m_2}}(\lambda_j^{m_2},x-i\e,\e)\right)}{\det_{1\le i,j\le N}\lambda_j^{i-1}}.\label{det_Z2}
\end{align}
Here $\lambda_1, \dots, \lambda_N$ are the eigenvalues of the external matrix $\Lambda$ in Miwa parametrization.
\end{lemma}
\begin{proof} 
These are Sato determinantal formulas for~\eqref{basis-P1orb1}--\eqref{basis-P1orb2}.
\end{proof}

By Theorem~\ref{BTH-KP} we know that $Z_{m_1,m_2}({ \bt}_{\rm I})$ and $Z_{m_1,m_2}({ \bt}_{\rm II})$ are KP tau-functions. 
Let us show that the point 
$\widetilde V_P^{\mathbb{P}^1_{m_1,m_2}}$ ($P=\mathrm{I}, \mathrm{II}$)
in the Sato Grassmannian 
defined by the bispectral choice~\eqref{basis-P1orb1}--\eqref{basis-P1orb2}
corresponds to $Z_{m_1,m_2}(\bt_P)$, i.e.,
\begin{align}
&Z_{m_1,m_2}(\bt_P)= \tau_{\widetilde V^{\mathbb{P}^1_{m_1,m_2}}_P}.\label{equalityI-II}
\end{align}
By Lemma \ref{Lemma3} functions $\psi_{A}^{\mathbb{P}^1_{m_1,m_2}}$ and $\psi_{B}^{\mathbb{P}^1_{m_1,m_2}}$ are the wave functions, therefore, it remains to prove that the coefficients \eqref{coef1} properly specify the freedom under the transformations \eqref{gaugef}. Theis follows from the string equation for the GW invariants of $\mathbb{P}^1_{m_1,m_2}$ \cite{Tseng10}:
\beq\label{string}
\sum_{a=0}^{{\ell-1}}\sum_{j\ge1}{t}^a_j\frac{\partial \mathcal{F}_{m_1,m_2}}{\partial {t}^a_{j-1}}
+\frac1{\e^2}t^{0}_0t^{m_1}_0
+\frac{1}{2m_1\e^2}\sum_{a=1}^{m_1-1}t^a_0t^{m_1-a}_0
+\frac{1}{2m_2\e^2}\sum_{a=m_1+1}^{\ell-1}t^a_0t^{\ell+m_1-a}_0
=\frac{\partial \mathcal{F}_{m_1,m_2}}{\partial {t}^{0}_0}.
\eeq

Indeed, by~\eqref{chII} it implies that
\beq\label{string-II}
\biggl(\sum_{k>0}\frac{k+m_2}{m_2}T_{k+m_2}\frac{\p}{\p T_k} +\frac{x}{\epsilon} T_{m_2}+\sum_{j=1}^{m_2-1}\frac{j(m_2-j)}{2m_2}T_jT_{m_2-j}-\frac{\p}{\p x}\biggr)Z_{m_1,m_2}({ \bt}_{\rm II})=0.
\eeq
Thus by~\eqref{principal} the $\phi^{\rm II}_B$ corresponding to $Z_{m_1,m_2}(\bt_{\rm II})$ satisfies the following equation:
\beq\label{principle_spe}
\biggl(\frac{z^{1-m_2}}{m_2}\frac{\p}{\p z}-\frac{x}{m_2\e z^{m_2}}-\frac{m_2-1}{2m_2 z^{m_2}}+\frac{\p}{\p x}\biggr)
\bigl(\phi_B(z^{m_2},x-\e,\e)\bigr)=0.
\eeq
Direct computation shows that this equation determines the coefficient $\alpha_B(\lambda,\e)$ in \eqref{bispB}, which implies 
By~\eqref{defi-phi-ev} and~\eqref{bispB}, $\phi_B^{\mathbb{P}^1_{m_1,m_2}}$ also satisfies~\eqref{principle_spe}. 
the validity of~\eqref{equalityI-II} with $P={\rm II}$. 
In a similar way, we can prove~\eqref{equalityI-II} with $P={\rm I}$.
We also refer to~\cite{Ale21,BDY16,YZ25} for similar determinations.

We also have the following explicit integral expressions:
\begin{align}
&\psi_{B}^{\mathbb{P}^1_{m_1,m_2}}(\lambda,x,\e)=
\frac{\sqrt{m_2}}{\sqrt{2\pi}}\e^{\frac1{2m_1}-\frac12+\frac{x-\lambda}{m_1\e}}\lambda^{\frac12+\frac1{2m_2}-\frac\lambda{m_2\e}}e^{\frac\lambda{m_2\e}}
\int_{0}^{+\infty} \chi^{\frac{\lambda-x}{\e}-\frac32}e^{\frac{\chi^{-m_1}}{m_1}-\frac{\chi^{m_2}}{m_2}\e^{-\frac{\ell}{m_1}}}d\chi \label{intI}
,\\
&\psi_{A}^{*,\mathbb{P}^1_{m_1,m_2}}(\lambda,x,\e)=
\frac{1}{\sqrt{2\pi m_1}}\e^{\frac1{2m_2}-\frac1{2}+\frac{x-\lambda}{m_2\e}}\lambda^{\frac1{2m_1}-\frac12-\frac{\lambda}{m_1\e}}e^{\frac{\lambda}{m_1\e}}
\int_0^{+\infty}\chi^{\frac{\lambda-x}{\e}-\frac32}e^{\frac{\chi^{-m_2}}{m_2}-\frac{\chi^{m_1}}{m_1}\e^{-\frac{\ell}{m_2}}}d\chi,\label{intII}
\end{align}
\begin{align}
&\psi_A^{\mathbb{P}^1_{m_1,m_2}}(\lambda,x,\e)
=
-i\frac{\sqrt{m_1}}{\sqrt{2\pi}}
\e^{\frac{1}{2m_1}-\frac12+\frac{x-\lambda}{m_1\e}}
\lambda^{\frac12-\frac{1}{2m_1}+\frac{\lambda}{m_1\epsilon}}
e^{-\frac{\lambda}{m_1\epsilon}}
\int_{\Gamma_{m_1}}
u^{-\frac{\lambda-x}{\e}-\frac12}
e^{
\frac{u^{m_1}}{m_1}
-\frac{u^{-m_2}}
{m_2}\e^{-\frac{\ell}{m_1}}}
du,
\\
&\psi_B^{*,\mathbb{P}^1_{m_1,m_2}}(\lambda,x,\e)
=
i\frac{1}{\sqrt{2\pi m_2}}\,
\e^{\frac{1}{2m_2}-\frac12+\frac{x-\lambda}{m_2\e}}
\lambda^{-\frac{1}{2m_2}-\frac12+\frac{\lambda}{m_2\e}}
e^{-\frac{\lambda}{m_2\e}}
\int_{\Gamma_{m_2}}
u^{-\frac{\lambda-x}{\e}-\frac12}
e^{
\frac{u^{m_2}}{m_2}
-\frac{u^{-m_1}}{m_1}\e^{-\frac{\ell}{m_2}}
}du.
\end{align}
Here $\Gamma_m$ is 
the path from $e^{-\frac{\pi i}{m}}\infty$ to $0$ and then to $e^{\frac{\pi i}{m}}\infty$.

We note that using~\eqref{bispA}--\eqref{bispB}, we have
\beq\label{PsihatPsi}
\Psi^{\mathbb{P}^1_{m_1,m_2}}(\lambda,x,\e)=\widehat\Psi\left(\frac{\lambda-x}{\e},\frac1\e\right)C(\lambda,\e),
\eeq
where $\widehat\Psi(z,s):=(\widehat\Psi_{ij}(z,s))_{i,j=1,\dots,\ell}$ is defined by
$$
\widehat\Psi_{ij}(z,s):=\left\{
\begin{array}{ll}
\widehat\psi_A\left(z-m_1+i, e^{2\pi \sqrt{-1}(1-j)}s\right), &j=1,\dots,m_1,\\
\\
\widehat\psi_B\left(z-m_1+i, e^{2\pi \sqrt{-1}(j-\ell)}s\right), &j=m_1+1,\dots,\ell,
\end{array}\right.
$$
and
\beq
C(\lambda,\e):=\blueag(\alpha_A(\lambda,\e),\dots,\alpha_A(e^{2\pi\sqrt{-1}(m_1-1)}\lambda,\e),\alpha_B(e^{2\pi\sqrt{-1}(m_2-1)}\lambda,\e),\dots,\alpha_B(\lambda,\e)).
\eeq
From this we see that $\Psi^{\mathbb{P}^1_{m_1,m_2}}(\lambda,x,\e)$, up to multiplying a diagonal matrix, 
is a matrix-valued function of $\frac{\lambda-x}\e$ and~$\frac1\e$.

Consider the basic MRs~\eqref{MR-defi} evaluated at the initial data~\eqref{P1orb1}--\eqref{P1orb2}, 
denoted by $R_a^{\mathbb{P}^1_{m_1,m_2}}(\lambda,x,\e)$, $a=1,\dots,\ell-1$.
\begin{lemma}\label{RM-bisp}
For $a=1,\dots,\ell-1$, we have
\beq
R_a^{\mathbb{P}^1_{m_1,m_2}}(\lambda,x,\e)
=\lambda^{q_a}\widehat\Psi\left(\frac{\lambda-x}\e,\frac1\e\right)P_a\widehat\Psi\left(\frac{\lambda-x}\e,\frac1\e\right)^{-1}.
\eeq
\end{lemma}
\begin{proof}
Evaluating~\eqref{MR-defi} to this initial data~\eqref{P1orb1}--\eqref{P1orb2}, we obtain for $a=1,\dots,\ell-1$,
\begin{align}
R_a^{\mathbb{P}^1_{m_1,m_2}}(\lambda,x,\e)
&=\lambda^{q_a}\Psi^{\mathbb{P}^1_{m_1,m_2}}(\lambda,x,\e)P_a\Psi^{\mathbb{P}^1_{m_1,m_2}}(\lambda,x,\e)^{-1}\\
&=\lambda^{q_a}\widehat\Psi\left(\frac{\lambda-x}\e,\frac1\e\right)P_a\widehat\Psi\left(\frac{\lambda-x}\e,\frac1\e\right)^{-1},\nn
\end{align}
where the second identity follows from~\eqref{PsihatPsi}.
\end{proof}
The case $m_2=1$ of the above lemma was proved in~\cite{HY25}.

\begin{remark}
From Lemma~\ref{RM-bisp} it follows that $R_a^{\mathbb{P}^1_{m_1,m_2}}(\lambda,x,\e)$ have the $M$-bispectrality, which confirms a conjecture in~\cite[Section~6.1]{DYZ20} for the model under consideration.
\end{remark}

Now we prove Theorem~\ref{conj}.
\begin{proof}[Proof of Theorem~\ref{conj}]
In was proved~\cite[Proposition~4]{HY25} that
\beq
M_a(z,s)=s^{1-q_a}\widehat\Psi(z,s)P_a\widehat\Psi(z,s)^{-1},\quad a=1,\dots,\ell-1.
\eeq
Then comparing this with Lemma~\ref{RM-bisp}, we obtain
\beq\label{R-M}
R_a^{\mathbb{P}^1_{m_1,m_2}}(\lambda,x,\e)=\lambda^{q_a}\e^{1-q_a}M_a\biggl(\frac{\lambda-x}{\e},\frac1\e\biggr),\quad a=1,\dots,\ell-1.
\eeq
From~\eqref{taustr-1}--\eqref{taustr-3} we see that 
the tau-structure defined in~\eqref{2point}--\eqref{1point} and that defined in~\cite{Carlet06}, excluding higher logarithmic flows, can only possibly differ by 
a sequence of additive constants. So the tau-function defined by~\eqref{taufun-1}--\eqref{taufun-3} and 
the one in~\cite{Carlet06} can only possibly differ by multiplying by the 
exponential of a quadratic function in $x,\bS$.
The validity of the Theorem~\ref{conj} with $k\ge3$ then 
 follows from the result of~\cite{CL13}, equation~\eqref{R-M} and Proposition~\ref{npoint}. 
 It follows from the observation that $R_a(\lambda)$ is homogenous of degree $m_1q_a$ with respect to $\deg$ that the tau-structure defined in~\eqref{2point}--\eqref{1point}
 is homogeneous with respect to $\deg$, and it is easy to verify that the tau-structure 
 (excluding higher logarithmic flows) from the definition of~\cite{Carlet06}
 is homogeneous of the same degree (which is nonzero except for the already-matched $\log u_{-m_2}$) with respect to $\deg$. 
 This, together with the fact that the two tau-structures 
 are both homogeneous of degrees~0 with respect to $\deg_\p$, leads to the validity of the Theorem~\ref{conj}. Here
 $\deg_\p \e:=1$ and $\deg_\p \p:=-1$. This completes the proof for $Q=1$, and
 the dependence on $Q$ can be recovered from the degree-dimension matching.
\end{proof}
 
Now we are ready to prove Theorem~\ref{MatInt}.

\begin{proof}[Proof of Theorem~\ref{MatInt}]
By~\eqref{intI}--\eqref{intII}, we have
\begin{align}\label{bas2}
\phi_{A}^{*,\mathbb{P}^1_{m_1,m_2}}(z^{m_1},x,\e)&=
\sqrt\frac{m_1}{2\pi\e}z^{\frac{m_1{+1}}2+\frac{x-z^{m_1}}{\e}}e^{\frac{z^{m_1}}{m_1\e}}
\int_\RR e^{\frac1\e\left(t\left(z^{m_1}-x-\frac\e2\right)+\frac{e^{-m_2 t}}{m_2}-\frac{e^{m_1t}}{m_1}\right)}d t,
\\
\phi_{B}^{\mathbb{P}^1_{m_1,m_2}}(z^{m_2},x,\e)&=
\sqrt{\frac{m_2}{2\pi\e}} z^{\frac{m_2{+1}}2+\frac{x-z^{m_2}}\e}e^{\frac{z^{m_2}}{m_2\e}}
\int_\RR e^{\frac1\e\left(t\left(z^{m_2}-x-\frac\e2\right)+\frac{e^{-m_1t}}{m_1}-\frac{e^{m_2t}}{m_2}\right)}d t. \label{bas3}
\end{align}
Together with Lemma~\ref{cor_det} and~\eqref{equalityI-II}, 
the proof is then similar to that in~\cite{Ale21}.
\end{proof}

\subsection{Relation to topological recursion}\label{sectiontoporec}
Matrix models of Theorem \ref{MatInt} (or, equivalently, integral description of the points of the Sato Grassmannian \eqref{bas2}--\eqref{bas3}),  also allow us to derive the topological recursion description of the GW invariants of $\mathbb{P}^1_{m_1,m_2}$. Namely, consider a genus zero spectral curve with an affine coordinate $z$ given by 
\beq\label{SC}
\mathtt{x}=z^{m_1}+z^{-m_2}+x,\quad \quad \mathtt{y}=\log(z).
\eeq
\begin{remark}
This spectral curve can be described by the equation
\beq
\mathtt{x}=e^{m_1\mathtt{y}}+e^{-m_2\mathtt{y}}+x,
\eeq
which can be obtained as a semi-classical limit of  the quantum spectral curve equation \eqref{qsc2}.
\end{remark}

We consider the differentials of topological recursion in two points, first at $z=\infty$ at the local coordinate $\mathtt{x}^{-\frac{1}{m_1}}$, then at $z=0$ at the local coordinate $\mathtt{x}^{-\frac{1}{m_2}}$. By \cite[Corollary 3.16]{ABDKS25} corresponding points of the Sato Grassmannian are given by \eqref{bas2}. To establish a complete identification one should care about the non-stable contributions. Moreover, the meanings of the integrals in \eqref{bas2} and in \cite[Corollary 3.16]{ABDKS25} are slightly different:  in \eqref{bas2} by definition the integral is a series  which is computed term by term giving a combination of the gamma-functions, and then one takes an asymptotic expansion of these functions, while in \cite[Corollary 3.16]{ABDKS25} we consider an asymptotic expansion of the integrals near a critical point of the potential. It is straightforward to check in the given case that two procedures lead to the same asymptotic series. 

\begin{prop}
Topological recursion on the spectral curve \eqref{SC} produces, up to a genus zero one point term, the tau-function $\tau_{\rm I}$ when one consider a point $z=\infty$ and a local coordinate $\mathtt{x}^{-\frac{1}{m_1}}$, and the tau-function $\tau_{\rm II}$ when one consider a point $z=0$ and a local coordinate $\mathtt{x}^{-\frac{1}{m_2}}$.
\end{prop}

In \cite[Section 6]{L25} this topological recursion description at $z=0$ was established as an non-equivariant limit of the equivariant theory.

We expect that in this case the dependence of the variables $t^0_a$, $a>0$, can be also derived from the differentials of topological recursion.
\begin{cnj}
All numbers \eqref{corr-gd} including those for $a_i=0$ can be extracted from the differentials on topological recursion on the spectral curve \eqref{SC} by the residues at $z=0$, $z=\infty$ and certain integrals from $0$ to $\infty$ generalizing those in \cite{BN}.
\end{cnj}

Note that permutation of $m_1$ and $m_2$ for the spectral curve \eqref{SC} corresponds to the change of the affine coordinate form $z$ to $z^{-1}$ combined with the change of the sign of $\mathtt{y}$. This describes a simple symmetry between the GW invariants of $\mathbb{P}^1_{m_1,m_2}$ and $\mathbb{P}^1_{m_2,m_1}$.

By expanding the differentials of the topological recursion at both $z=0$ and $z=\infty$, one can construct a tau-function of the two-component KP hierarchy, thereby unifying the tau-functions $\tau_{\rm I}$ and $\tau_{\rm II}$ (see~\cite[Section~2.8]{ABDKS26}). This construction further allows for a matrix model description of the resulting two-component KP tau-function. We expect that this tau-function can be identified with the non-equivariant limit of the two-component KP tau-function introduced by Johnson~\cite{J14}.

It will be interesting to construct a matrix model description for the full partition function of GW invariants of $\mathbb{P}^1_{m_1,m_2}$,
which is described by the extended bigraded Toda hierarchy. However, even for the ordinary GW theory of  $\mathbb{P}^1$ such a deformation of the matrix model \eqref{OrigMM} is not known yet. 

\begin{remark}
We expect that the same results, namely, explicit integral descriptions of the points of the Sato Grassmannian and associated to them Kontsevich-type
matrix models, can be derived from the free fermion description of the equivariant orbifold GW invariants derived by Johnson \cite{J14} as a generalization
of the Okounkov--Pandharipande description of the original equivariant GW invariants of $\mathbb{P}^1$ \cite{OP06}. For $m_1=1$ (equivalently, $m_2=1$) this was derived in \cite{Ale21,CG24}.
\end{remark}

\appendix
\section{Low-rank combinations for Drinfeld--Sokolov hierarchies}\label{appa}

The rank-1 MR combinations in Section~\ref{section:BTH-KP} lead to the scalar kernels of Proposition~\ref{tau-B}. 
In this section, we consider similar low-rank combinations for the Drinfeld--Sokolov hierarchies associated with simple Lie algebras of type $A, B, C, D$ and $G_2$. 

First we recall the MR method of the DS hierarchy following~\cite{BDY21}. 
Let $\mathfrak g$ be a complex simple Lie algebra of rank $n$, with Coxeter number $h$, dual Coxeter number $h^\vee$, exponents $m_1,\ldots,m_n$, highest root $\theta$
and
the normalized Cartan-Killing form defined by
\beq
(x|y):=\frac1{2h^{\vee}}\tr(\ad_x\ad_y),\quad \forall x,y\in\mathfrak g.
\eeq
We denote by $\deg$ the principal gradation.
Set
\beq
\Lambda=\lambda E_{-\theta}+\sum_{i=1}^n E_i,
\eeq
where $E_i$ and $E_{-\theta}$ are normalized root vectors for the simple roots and $-\theta$, respectively. 
Let $\Lambda_{j}$, $j\in E:=\cup_{a=1}^n(m_a+h\ZZ)$, be a homogenous basis of $\Ker \,\ad_{\Lambda}\subset\mathfrak g\otimes\CC[\lambda,\lambda^{-1}]$ normalized as in~\cite{BDY21}.

Denote by $\mathfrak b=\mathfrak g^{\le0}$ a Borel subalgebra of $\mathfrak g$, and $\mathfrak n=\mathfrak g^{<0}$ a nilpotent subalgebra.
Let 
\beq
\mathcal L=\p_x+\Lambda(\lambda)+q(x),\quad q(x)\in\mathfrak b.
\eeq
Set $\mathcal{A}^q=\CC[q,q_x,q_{2x},\dots]$.
The basic resolvents $R_a(\lambda;q,q_x,\dots)\in\mathcal{A}^q\otimes\mathfrak g((\lambda^{-1}))$, $a=1,\dots,n$ of $\mathcal L$ are defined as the unique solutions to
\begin{align}
&[\mathcal L,R_a(\lambda;q,q_x,\dots)]=0,\\
&R_a(\lambda;q,q_x,\dots)=\Lambda_{m_a}+\text{lower order terms with respect to}\deg,\\
&(R_a(\lambda;q,q_x,\dots)|R_b(\lambda;q,q_x,\dots))=h\delta_{a+b,n+1}\lambda,
\end{align}
together with the requirements that $R_a(\lambda;q,q_x,\dots)$ are homogeneous of
degree $m_a$ with respect to the extended principal gradation defined by further assigning degrees to entries
of $q$ so that $q$ is homogeneous of degree 1.

For any tau-function of DS hierarchy, its $k$-point function can be expressed~\cite[Proposition~2.7.2]{BDY21} by the basic resolvents $R_a(\lambda;q,q_x,\dots)$, $a=1,\dots,n$.

Similar to our discussion in Section~\ref{section:BTH-KP}, a rank $j$ combination of the basic resolvents under suitable representation leads to a formula similar to Proposition~\ref{tau-B} with $B$-kernel becoming a $j\times j$ matrix.
Moreover, there exist a matrix $U$ such that 
\beq
R_a(\lambda;q,q_x,\dots)=e^{\mathrm{ad}_U}(\Lambda_{m_a}).
\eeq
So the problem becomes finding low rank combinations of $\Lambda_{m_a}$ ($a=1,\dots,n$) under representation 
and possibly the identity matrix. Below we take representation of simple Lie algebras like in~\cite{DS85, BFOFW90}.

{\bf The case $A_{n}$.}
In this case, the Coxeter number $h=n+1$, and the exponents are
\beq
m_a=a,\quad a=1,\dots,n.
\eeq
We will take the usual basic representation $\mathfrak{sl}_{n+1}(\CC)$, where
\begin{align}
\Lambda=\lambda e_{1,n+1}+\sum_{i=1}^{n}e_{i+1,i},
\quad
\Lambda_{a}=\Lambda^{a},\quad a=1,\dots,n.
\end{align}
Computing the eigenvalues, we find that there exist a matrix $P$ such that
\beq
\Lambda=\lambda^{\frac{1}{n+1}}P {\rm diag}(1,\xi_{n+1},\dots,\xi_{n+1}^{n}) P^{-1}.
\eeq
So for $a=1,\dots,n$,
\beq
\Lambda_a=\lambda^{\frac{a}{n+1}}P {\rm diag}(1,\xi^a_{n+1},\dots,\xi_{n+1}^{an}) P^{-1}.
\eeq
Then 
\beq
I_{n+1}+\sum_{a=1}^{n}{\lambda^{-\frac{a}{n+1}}\Lambda_a}=P {\rm diag}(n+1,0,\dots,0) P^{-1},
\eeq
is a rank-$1$ matrix.

{\bf The case $B_{n}$.}
The Coxeter number $h=2n$, and the exponents are
\beq
m_a=2a-1,\quad a=1,\dots,n.
\eeq
We take the representation $\mathfrak{so}_{2n+1}(\CC)$, where
\begin{align}
\Lambda=\frac{\lambda}2 (e_{1,2n}+e_{2,2n+1})+\sum_{i=1}^{2n}e_{i+1,i},
\quad
\Lambda_{2a-1}=\Lambda^{2a-1},\quad a=1,\dots,n.
\end{align}
Computing the eigenvalues, we find that there exist a matrix $P$ such that
\beq
\Lambda=\lambda^{\frac{1}{2n}}P {\rm diag}(0, 1,\xi_{2n},\dots,\xi_{2n-1}^{2n}) P^{-1},
\eeq
where $\xi_{m}:=e^{\frac{2\pi i}{m}}$.
So for $a=1,\dots,n$,
\beq
\Lambda_{2a-1}=\lambda^{\frac{2a-1}{2n}}P {\rm diag}(0,1,\xi^{2a-1}_{2n},\dots,\xi_{2n}^{(2a-1)(2n-1)}) P^{-1}.
\eeq
Then there is no rank-$1$ linear combination of $I_{2n+1}$ and $\Lambda_{2a-1}, a=1,\dots,n$,
and we have a rank-$2$ combination:
\beq
\sum_{a=1}^{n}{\lambda^{-\frac{2a-1}{2n}}\Lambda_a}=P {\rm diag}(0,n,\overbrace{0,\dots,0}^{n-1},-n,\overbrace{0,\dots,0}^{n-1}) P^{-1}.
\eeq

{\bf The case $C_{n}$.}
The Coxeter number $h=2n$, and the exponents are
\beq
m_a=2a-1,\quad a=1,\dots,n.
\eeq
We take the representation $\mathfrak{sp}_{2n}(\CC)$, where
\begin{align}
\Lambda={\lambda}e_{1,2n}+\sum_{i=1}^{2n-1}e_{i+1,i},
\quad
\Lambda_{2a-1}=\Lambda^{2a-1},\quad a=1,\dots,n.
\end{align}
As computed in the case $A_n$, there exist a matrix $P$ such that
\beq
\Lambda=\lambda^{\frac{1}{2n}}P {\rm diag}(1,\xi_{2n},\dots,\xi_{2n-1}^{2n}) P^{-1}.
\eeq
So for $a=1,\dots,n$,
\beq
\Lambda_{2a-1}=\lambda^{\frac{2a-1}{2n}}P {\rm diag}(1,\xi^{2a-1}_{2n},\dots,\xi_{2n}^{(2a-1)(2n-1)}) P^{-1}.
\eeq
Then there is no rank-$1$ linear combination of $I_{2n}$ and $\Lambda_{2a-1}, a=1,\dots,n$,
and we have a rank-$2$ combination:
\beq
\sum_{a=1}^{n}{\lambda^{-\frac{2a-1}{2n}}\Lambda_a}=P {\rm diag}(n,\overbrace{0,\dots,0}^{n-1},-n,\overbrace{0,\dots,0}^{n-1}) P^{-1}.
\eeq

{\bf The case $D_{n}$.}
The Coxeter number $h=2n-2$ and the exponents are
\beq
m_a=2a-1,\quad a=1,\dots,n-1,\quad m'_{n}=n-1.
\eeq
We take the representation $\mathfrak{so}_{2n}(\CC)$, where
\begin{align}
\Lambda&=\frac{\lambda}2(e_{1,2n-1}+e_{2,2n})+\sum_{i=1}^{n-1}(e_{i+1,i}+e_{2n+1-i,2n-i})+\frac12(e_{n+1,n-1}+e_{n+2,n}),\\
\Lambda_{m_a}&=\Lambda^{2a-1},\quad a=1,\dots,n-1,\\
\Lambda_{m'_{n-1}}&=\kappa\left(e_{n,1}-\frac12e_{n+1,1}-\frac\lambda2e_{n,2n}+\frac\lambda4e_{n+1,2n}+(-1)^n(e_{2n,n+1}-\frac12e_{2n,n}-\frac\lambda2e_{1,n+1}+\frac\lambda4e_{1,n})\right),
\end{align}
where $\kappa=1$ if $n$ is even and $\kappa=\sqrt{-1}$ if $n$ is odd.
Computing the eigenvalues, there exist a matrix $P$ such that
\begin{align}
\Lambda&=\lambda^{\frac{1}{2n-2}}P {\rm diag}(0,0,1,\xi_{2n-2},\dots,\xi_{2n-3}^{2n-2}) P^{-1},\\
\Lambda_{m'_{n-1}}&=\lambda^{\frac12}P{\rm diag}(1,-1,0,\dots,0)P^{-1}.
\end{align}
So for $a=1,\dots,n-1$,
\beq
\Lambda_{m_a}=\lambda^{\frac{2a-1}{2n-2}}P {\rm diag}(0,0,1,\xi^{2a-1}_{2n-2},\dots,\xi_{2n-2}^{(2a-1)(2n-3)}) P^{-1},
\eeq
Then there is no rank-$1$ linear combination of $I_{2n}$, $\Lambda_{2a-1}, a=1,\dots,n-1$, and $\Lambda_{m'_n}$.
For rank-$2$ combinations, $\Lambda_{m_{n-1}'}$ itself has rank $2$, and the combination
\beq
\sum_{a=1}^{n-1}{\lambda^{-\frac{2a-1}{2n-2}}\Lambda_{2a-1}}=P {\rm diag}(0,0,n-1,\overbrace{0,\dots,0}^{n-2},-(n-1),\overbrace{0,\dots,0}^{n-2}) P^{-1}
\eeq
has also rank $2$.

{\bf The case $G_2$.}
The Coxeter number $h=6$ and the exponents are
\beq
m_1=1,\quad m_2=5.
\eeq
We work in the seven-dimensional faithful representation of $G_2$ (cf.~\cite[Appendix B]{BFOFW90}), where
\begin{align}
\Lambda=\Lambda_1=
\begin{pmatrix}
0 & 1 & 0 & 0 & 0 & 0 & 0\\
0 & 0 & 1 & 0 & 0 & 0 & 0\\
0 & 0 & 0 & 2 & 0 & 0 & 0\\
0 & 0 & 0 & 0 & 2 & 0 & 0\\
0 & 0 & 0 & 0 & 0 & 1 & 0\\
\frac{\lambda}{2} & 0 & 0 & 0 & 0 & 0 & 1\\
0 & \frac{\lambda}{2} & 0 & 0 & 0 & 0 & 0
\end{pmatrix},
\quad
\Lambda_5=\frac12\Lambda^5=
\begin{pmatrix}
0 & 0 & 0 & 0 & 0 & 2 & 0\\
\lambda & 0 & 0 & 0 & 0 & 0 & 2\\
0 & 2\lambda & 0 & 0 & 0 & 0 & 0\\
0 & 0 & \lambda & 0 & 0 & 0 & 0\\
0 & 0 & 0 & \lambda & 0 & 0 & 0\\
0 & 0 & 0 & 0 & 2\lambda & 0 & 0\\
0 & 0 & 0 & 0 & 0 & \lambda & 0
\end{pmatrix}.
\end{align}
Then there exist a matrix $P$ such that
\begin{align}
\Lambda_1&=(4\lambda)^{\frac{1}{6}}P {\rm diag}(0,1,\xi_{6},\dots,\xi_6^5) P^{-1},\\
\Lambda_5&=\frac12(4\lambda)^{\frac{5}{6}}P {\rm diag}(0,1,\xi^{-1}_{6},\dots,\xi_6^{-5}) P^{-1},
\end{align}
where $\xi_{m}:=e^{\frac{2\pi i}{m}}$.
Then there is no rank-$1,2,3$ linear combination of $I_{7}$, $\Lambda_{1}$ and $\Lambda_5$,
and we have a rank $4$ combination:
\beq
(4\lambda)^{-\frac16}\Lambda_1-2(4\lambda)^{-\frac56}\Lambda_5
=P{\rm diag}(0,0,\xi_6-\xi_6^{5},\xi_6^2-\xi_6^{4},0,\xi_6^4-\xi_6^{2},\xi_6^5-\xi_6).
\eeq

\end{document}